\documentclass[aps,prb,twocolumn,superscriptaddress,longbibliography]{revtex4-2}

\usepackage{amsmath,amssymb}
\usepackage{graphicx}
\usepackage{xcolor}
\usepackage[colorlinks=true,citecolor=blue,linkcolor=blue,urlcolor=blue]{hyperref}

\newcommand{\CSS}{Co$_3$Sn$_2$S$_2$}

\begin{document}

\title{Topological band crossings across the Curie transition in the kagome Weyl semimetal \texorpdfstring{\CSS}{Co3Sn2S2}}

\author{Yuan Tian}
\affiliation{Department of Physics and Astronomy, University of California, Davis, California 95616, USA}
\author{Thomas P. Devereaux}
\affiliation{Department of Materials Science and Engineering, Stanford University, Stanford, California 94305, USA}
\affiliation{Stanford Institute for Materials and Energy Sciences, SLAC National Accelerator Laboratory, Menlo Park, California 94025, USA}
\author{Richard T. Scalettar}
\affiliation{Department of Physics and Astronomy, University of California, Davis, California 95616, USA}
\author{Sergey Y. Savrasov}
\affiliation{Department of Physics and Astronomy, University of California, Davis, California 95616, USA}

\date{\today}

\begin{abstract}
The kagome ferromagnet \CSS\ is a magnetic Weyl semimetal whose Weyl points exist only because of the exchange splitting, so that the nature of its Curie transition decides the fate of its topology. We study the electrons near the Curie temperature $T_C$ with a three-dimensional kagome tight-binding model of the Co band at the Fermi level, fitted to the local-density approximation and subjected to an on-site Hubbard interaction $U$. Treating the slow spin fluctuations near $T_C$ as static, we sample the exchange fields by Monte Carlo and solve the electronic problem exactly in each configuration. The local moments survive the transition with nearly their full magnitude, and above $T_C$ the electrons at the Fermi level show a momentum-selective pseudogap, deepest near the saddle points of the band, instead of a broadened quasiparticle peak. We also perform determinant quantum Monte Carlo and dynamical mean-field theory calculations, which show that at high temperatures the self-energy is largely local. Near $T_C$, however, the dynamical mean-field spectrum exhibits a well-defined quasiparticle peak broadened by a scattering rate of about $0.04$~eV, with no mass enhancement, in contrast to the pseudogap of the Monte Carlo spectra, which we trace to disordered local moments with short-range correlations that are missing in the single-site theory. We therefore embed the momentum- and frequency-dependent self-energies $\Sigma(\mathbf{k},\omega)$ extracted from the Monte Carlo simulations into the density-functional band structure and trace the topological band crossings across the transition: the Weyl points of the ferromagnet become, above $T_C$, Dirac crossings of the spin-mixed Hubbard bands of $d_{x^2-y^2}$ and $d_{z^2}$ character, which remain close to the Weyl points in momentum and energy rather than moving to the crossings of the non-magnetic band structure.
\end{abstract}

\maketitle

\section{Introduction}
\label{sec:intro}

The shandite \CSS\ has become the prototypical ferromagnetic Weyl semimetal. Its rhombohedral structure (space group $R\bar{3}m$) consists of Co$_3$Sn kagome layers separated by S and Sn, and below $T_C \approx 177$~K the Co moments order ferromagnetically along the $c$ axis with a small moment of about $0.3\,\mu_B$ per Co and a strong uniaxial anisotropy~\cite{Vaqueiro2009,Schnelle2013}. Band-structure calculations and photoemission identified the ordered state as a half-metallic ferromagnet, in which the minority-spin channel is gapped while the majority channel forms a compensated semimetal with small electron and hole pockets~\cite{Holder2009,Schnelle2013}. In the majority channel, band inversions produce nodal lines that spin--orbit coupling gaps except at three pairs of Weyl points located only about 60~meV above the Fermi level~\cite{Liu2018,Wang2018}, realizing the time-reversal-breaking Weyl semimetal anticipated theoretically~\cite{Wan2011,Burkov2011,Armitage2018}. The proximity of the Weyl points and the gapped nodal lines to $E_F$ gives rise to a giant intrinsic anomalous Hall effect~\cite{Nagaosa2010}, with an anomalous Hall conductivity of about $1130~\Omega^{-1}\,\mathrm{cm}^{-1}$ and an anomalous Hall angle reaching 20\%, together with a negative longitudinal magnetoresistance attributed to the chiral anomaly~\cite{Liu2018}; the intrinsic anomalous Hall conductivity scales linearly with the magnetization~\cite{Wang2018}. Angle-resolved photoemission spectroscopy (ARPES) subsequently observed the surface Fermi arcs and bulk bands that disperse linearly toward point-like Fermi surfaces identified with the Weyl points~\cite{LiuDF2019}; since the calculated Weyl points lie slightly above $E_F$, the photoemission data probe the occupied part of the Weyl cones and rely on the comparison with calculations. Scanning tunneling spectroscopy, which also probes unoccupied states, resolved the Fermi arcs on different surface terminations~\cite{Morali2019}, and high-resolution ARPES directly visualized the spin--orbit gaps along the nodal lines~\cite{LiuDF2022}. Because its topological band structure is tied to a simple, quasi-two-dimensional ferromagnetic order, \CSS\ is an exceptionally clean setting to study how magnetism controls electronic topology.

Since the Weyl points exist only because of the exchange splitting, their fate is decided by how the magnetic order is lost. Temperature-dependent ARPES finds that the surface Fermi arcs disappear above $T_C$ and interprets the transition as a topological phase transition driven by the collapse of the exchange splitting~\cite{LiuDF2021}, and that spin--orbit-gapped ferromagnetic Weyl loops evolve into paramagnetic Dirac loops, so that oppositely charged Weyl points annihilate~\cite{Belopolski2021}. A combined ARPES and first-principles study, however, reported spectral changes across $T_C$ that are not consistent with a simple lifting of the exchange splitting, and argued that \CSS\ evolves from a Mott ferromagnet below $T_C$ to a correlated metal above it~\cite{Rossi2021}. Optical spectroscopy has likewise been interpreted in opposite ways: one study found a band shift that follows the magnetization and only a weak band renormalization~\cite{Yang2020}, whereas another found the electronic kinetic energy reduced to about half of its band value and a correlation-flattened band near $E_F$, consistent with a local Coulomb interaction of about 4~eV~\cite{Xu2020}. ARPES on doped crystals measured into the paramagnetic phase separates the band shifts caused by doping from those caused by magnetism~\cite{Lohani2023}, while spatially resolved photoemission reveals mesoscale variations of the surface electronic structure that complicate such comparisons~\cite{Sreedhar2025}. The magnetism itself is unconventional close to $T_C$: a low-field anomalous phase with very slow spin dynamics appears just below the transition~\cite{Kassem2017}, the critical behavior deviates from standard second-order scaling~\cite{Kassem2020}, and muon spin rotation indicates a competing magnetic phase whose volume fraction grows toward $T_C$~\cite{Guguchia2020}. Density-functional theory describes the ferromagnetic ground state well, but it offers no description of a paramagnet with fluctuating moments. It therefore remains unclear whether the exchange splitting collapses at $T_C$ or survives locally as fluctuating moments, how strongly the electrons are correlated, and how the spin fluctuations near the transition renormalize and scatter the quasiparticles. The correlated paramagnetic state from which the Weyl ferromagnet emerges is thus still poorly understood.

Near a continuous ferromagnetic transition, the effective interaction between electrons is dominated by long-wavelength spin fluctuations, and the spin susceptibility develops a peak at $\mathbf{q}=0$ that diverges as $T\to T_C$. For small $q$ and $\omega$ it is well approximated by a Lorentzian in momentum with relaxational dynamics,
\begin{equation}
\chi(\mathbf{q},\omega)=\frac{\chi_0}{1+\xi^2q^2-i\omega/(\Gamma_0 q)}
=\frac{V(\mathbf{q})}{\omega_m(\mathbf{q})-i\omega},
\label{eq:obm}
\end{equation}
where $\chi_0$ is the uniform static susceptibility, $\xi$ the magnetic correlation length, and $\Gamma_0$ the Landau damping by particle--hole excitations, with $\omega_m(\mathbf{q})=\Gamma_0 q\,(1+\xi^2q^2)$ and $V(\mathbf{q})=\chi_0\Gamma_0 q$. The spectral function $\mathrm{Im}\,\chi$ peaks at the characteristic paramagnon frequency $\omega_m(\mathbf{q})$: the paramagnons are overdamped, and because the magnetization is conserved, $\omega_m(\mathbf{q})$ vanishes as $q\to0$, so that the long-wavelength fluctuations are slow at any distance from the transition. We refer to Eq.~(\ref{eq:obm}) as the overdamped boson model. Paramagnons of this kind were introduced to explain the mass enhancement and the suppression of phonon-mediated superconductivity in nearly ferromagnetic metals~\cite{Berk1966,Doniach1966}, became the basis of the self-consistent renormalization theory of itinerant ferromagnetism~\cite{Moriya1973,Moriya1985} and of quantitative models of weak itinerant ferromagnets~\cite{Lonzarich1985}, and were observed directly as quasielastic neutron scattering with a linewidth proportional to $q$ in the weak itinerant ferromagnet MnSi~\cite{Ishikawa1985}. The relaxational form is also the one underlying the Hertz--Millis theory of metallic quantum criticality~\cite{Hertz1976,Millis1993}.

The same phenomenology became a central tool in the theory of the cuprates, where the boson is peaked at the antiferromagnetic wave vector. Millis, Monien and Pines introduced it to describe the antiferromagnetic spin fluctuations seen in nuclear relaxation~\cite{Millis1990}, Monthoux, Balatsky and Pines used it to obtain $d$-wave pairing~\cite{Monthoux1991,Monthoux1993}, building on the finding that antiferromagnetic fluctuations favor $d$-wave pairing in the Hubbard model~\cite{Scalapino1986}, and the approach was reviewed in Ref.~\cite{Scalapino2012}. Scattering by such a mode concentrates at hot spots of the Fermi surface~\cite{Hlubina1995}; thermally excited, quasi-static fluctuations produce precursor pseudogaps~\cite{Vilk1997,Schmalian1998}, a problem whose static limit can be treated to all orders following the fluctuating-Peierls solutions of Lee, Rice and Anderson~\cite{Lee1973} and Sadovskii~\cite{Sadovskii1979}; and the spin-fermion model built on this boson became a quantitative theory of the quantum-critical normal state~\cite{Abanov2003,Metlitski2010}. In the charge channel, the overdamped boson near an incommensurate charge-density-wave instability was developed by Castellani, Di Castro and Grilli~\cite{Castellani1995,Perali1996} and later connected to the dynamical charge-density fluctuations observed by resonant x-ray scattering in the cuprates~\cite{Caprara2017,Arpaia2019}. Most recently, an overdamped charge boson concentrated on hot lines of the Fermi surface was used to describe the electron--boson coupling and superconductivity in Ba$_{1-x}$K$_x$BiO$_3$~\cite{Wan2026}, and charge fluctuations at van Hove filling of the kagome lattice, where sliding nesting turns the boson into ridges or peaks with distinct effects on the electrons, were shown to produce a pseudogap at the saddle points of CsV$_3$Sb$_5$~\cite{Tian2026}, complementing the calculation of charge-fluctuation-mediated pairing in this material~\cite{Tian2025}. The ferromagnetic case differs from all of these in an essential way: the boson is centered at $\mathbf{q}=0$, so that every point of the Fermi surface is scattered within its own neighborhood, without nesting or hot spots, and the conservation of the order parameter makes the long-wavelength fluctuations intrinsically slow.

In this work we use this model to calculate the self-energies of the electrons and to address the evolution of the one-electron spectra and topological band crossings of \CSS\ near $T_C$. Within the overdamped boson model we obtain closed-form one-loop self-energies, which show that scattering by fluctuations centered at $\mathbf{q}=0$ is controlled by the local Fermi velocity and is strongest near the van Hove saddle points of the band. Since the long-wavelength fluctuations near $T_C$ are slow, we then treat them as frozen and solve the electronic problem exactly in Monte Carlo--sampled configurations of a static exchange field~\cite{Yunoki1998,Kumar2006}, using a kagome tight-binding model of the Co bands fitted to the local-density approximation. We cross-check these simulations against determinant quantum Monte Carlo~\cite{Blankenbecler1981,White1989} at high temperatures and compare with the results obtained from local self-energies computed in dynamical mean-field theory (DMFT)~\cite{Georges1996,Kotliar2006}. While the two agree at high temperatures, we find that near $T_C$ single-site DMFT misses both the static character of the moments (they fluctuate on a time scale long compared with the electronic one) and their short-range correlations, which together produce the pseudogap, even though the self-energy remains nearly local in momentum; we separate the two effects by comparing with static disordered local moments. We therefore embed the momentum- and frequency-dependent self-energies $\Sigma(\mathbf{k},\omega)$ extracted from the Monte Carlo simulations into the density-functional band structure and follow the band crossings that carry the topology through the transition.

Our central result is that the local moments of \CSS\ survive the Curie transition, so that the exchange splitting does not collapse at $T_C$ but is turned into a lower and an upper Hubbard band, spin-polarized below $T_C$ and spin-mixed above it. We trace the topological band crossings across the transition: below $T_C$ they are the Weyl points of the ferromagnet, and above $T_C$ the same crossings, now between the spin-mixed Hubbard bands of $d_{x^2-y^2}$ and $d_{z^2}$ character, become Dirac crossings of the averaged spectrum. These Dirac points remain close to the momenta and energies of the Weyl points instead of moving to the crossings of the non-magnetic band structure. They form because the disordered moments bring both spin species to the same momentum, not because Weyl points of opposite chirality migrate through the Brillouin zone and annihilate.

The paper is organized as follows. In Sec.~\ref{sec:model} we describe the density-functional calculations for \CSS\ and our tight-binding fit to them, introduce the overdamped boson model, and derive the one-loop self-energy, with analytical results in the limit of infinite correlation length, where the boson becomes a $\delta$ function at $\mathbf{q}=0$. In Sec.~\ref{sec:mc} we describe the static Monte Carlo method, present the simulated Curie transition, from which we deduce the parameters of the overdamped boson model, and discuss the calculated spectral functions of the electrons at the Fermi level. Section~\ref{sec:dqmc} compares these results with determinant quantum Monte Carlo and dynamical mean-field theory. In Sec.~\ref{sec:topo} we embed the momentum- and frequency-dependent self-energies into the density-functional band structure and follow the topological band crossings across $T_C$, and Sec.~\ref{sec:concl} presents our conclusion.

\section{Electronic structure and the overdamped boson model}
\label{sec:model}

\subsection{Density-functional calculations and tight-binding fit}
\label{sec:dft}

\begin{figure}[t]
\centering
\includegraphics[width=0.78\columnwidth,trim=45 127 73 108,clip]{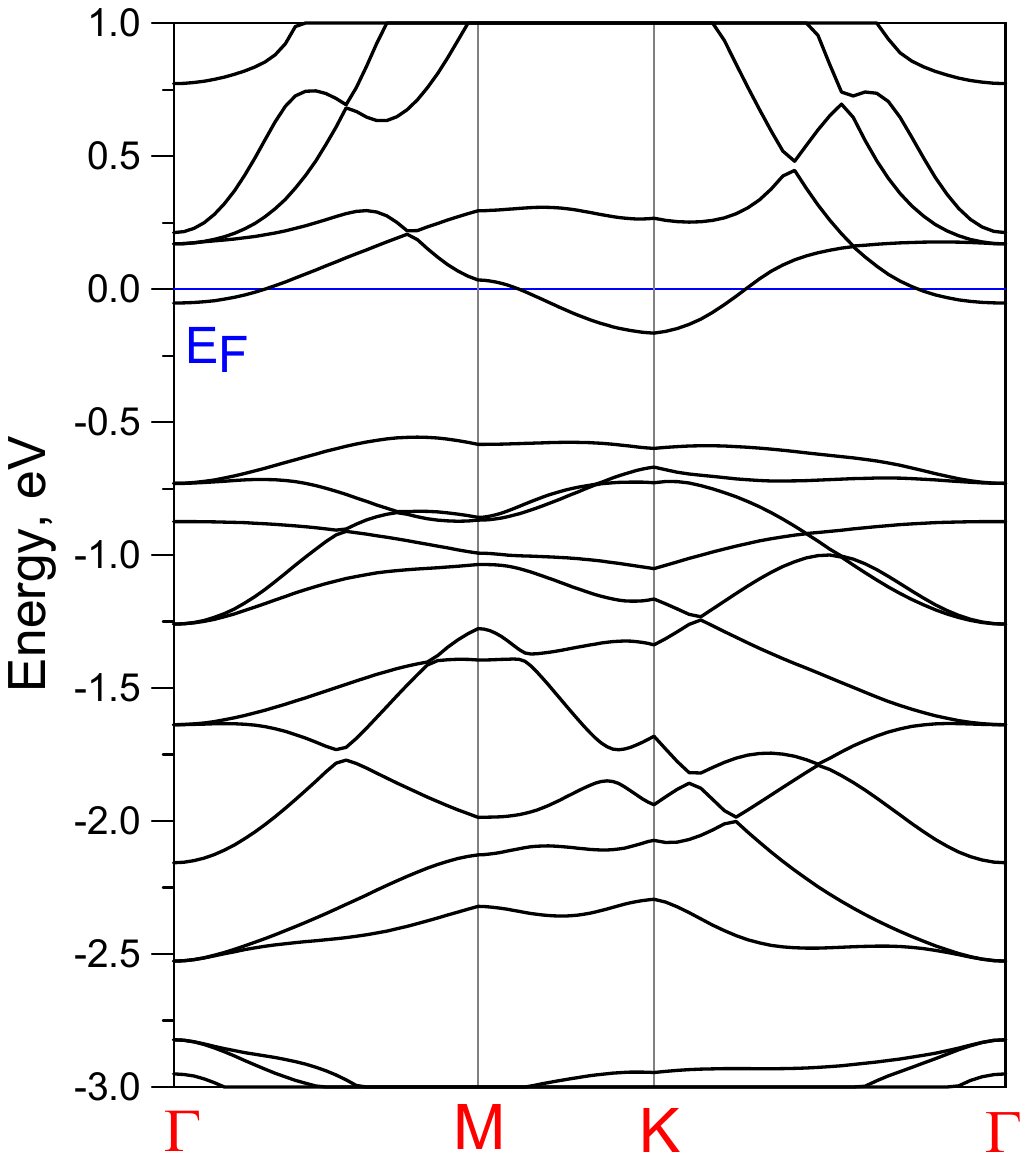}\\[2pt]
\includegraphics[width=0.6\columnwidth]{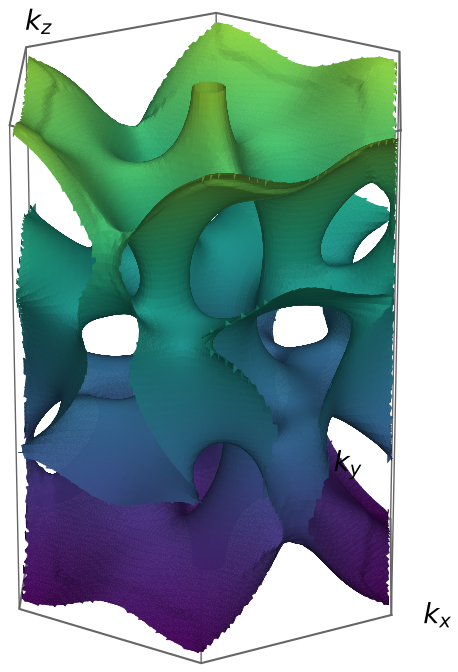}
\caption{Non-magnetic LDA electronic structure of \CSS. Top: bands along $\Gamma$--M--K--$\Gamma$ in the $k_z=0$ plane. Bottom: Fermi surface of the band crossing $E_F$ over a full period in $k_z$, $|k_z|\le1.5$ in units of $2\pi/c$ (a hexagonal prism, which is a primitive cell of the reciprocal lattice), colored by $k_z$.}
\label{fig:lda}
\end{figure}

\begin{figure*}[t]
\centering
\begin{minipage}[b]{0.36\textwidth}\centering
\includegraphics[width=\textwidth]{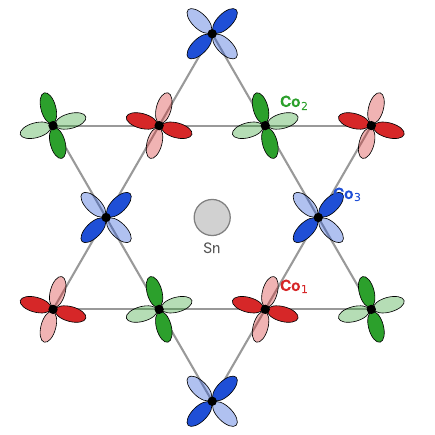}\\[-2pt]{\small (a)}
\end{minipage}\hfill
\begin{minipage}[b]{0.52\textwidth}\centering
\includegraphics[width=\textwidth,trim=13 144 111 142,clip]{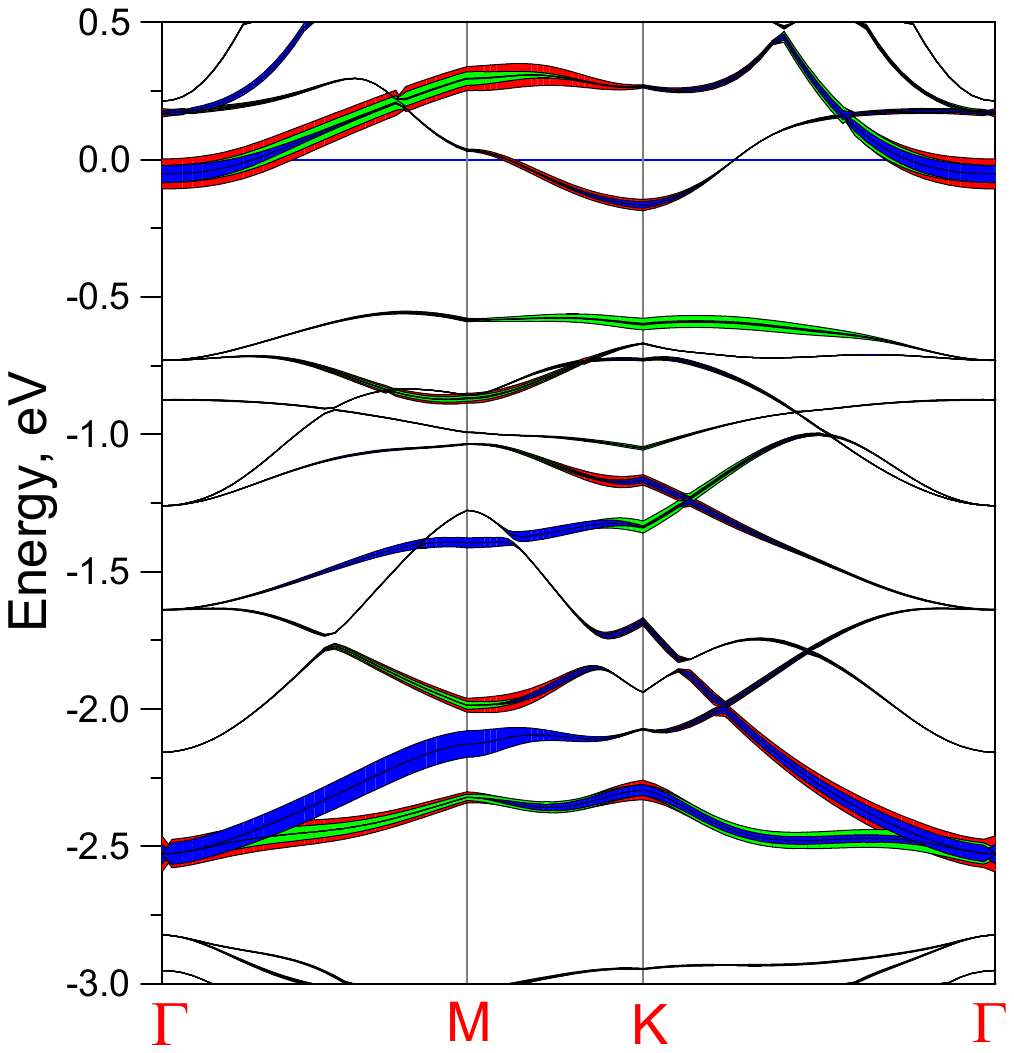}\\[-2pt]{\small (b)}
\end{minipage}
\caption{Orbital character of the band at $E_F$. (a) Local Co~$3d_{x^2-y^2}$ orbitals on the kagome lattice, rotated about the $c$ axis by $-\pi/12$ (Co$_1$), $\pi/12$ (Co$_2$), and $\pi/4$ (Co$_3$) so that they follow the local $C_3$ symmetry of the Co triangles; the two shades mark the two signs of each orbital, and the gray circle marks the Sn atom at the center of a hexagon. (b) LDA bands along $\Gamma$--M--K--$\Gamma$ in the $k_z=0$ plane, with the weights of the local $d_{x^2-y^2}$ orbitals of Co$_1$ (red), Co$_2$ (green), and Co$_3$ (blue).}
\label{fig:orbitals}
\end{figure*}

We performed density-functional calculations for \CSS\ in the local-density and local spin-density approximations (LDA and LSDA) with the full-potential linear muffin-tin orbital method of Ref.~\cite{Savrasov1992,Savrasov1996}. The calculations from which the tight-binding model below is fitted omit spin--orbit coupling (it affects the band at $E_F$ by only a few meV away from band crossings); spin--orbit coupling is included in the LDA and LSDA calculations in our discussion of the topological band crossings across the Curie transition (Sec.~\ref{sec:topo}). We used the experimental rhombohedral structure (space group $R\bar{3}m$) with hexagonal lattice constants $a=5.369$~\AA\ and $c=13.176$~\AA~\cite{Liu2018,Vaqueiro2009}. The self-consistent calculation used a $6\times6\times6$ $\mathbf{k}$ mesh, and the bands were then evaluated on a dense grid of $31\times31\times31$ points spanning a full period in $k_z$. Exchange and correlation are treated in the local (spin) density approximation with the parametrization of Vosko, Wilk, and Nusair~\cite{VWN1980}. The Co atoms form kagome layers stacked in an $ABC$ sequence along $c$, so that the primitive rhombohedral cell contains a single kagome layer with three Co atoms; one Sn atom sits at the center of each kagome hexagon and the other between the layers, and the S atoms lie alternately above and below the Co triangles~\cite{LiuDF2019}.

The LDA bands in the $k_z=0$ plane are shown in Fig.~\ref{fig:lda}. A single band of mainly Co~$3d$ character crosses the Fermi level $E_F$, with a width of about $0.4$~eV in this plane. Below, it is separated by about $0.4$~eV from the manifold of occupied Co~$d$ and Sn and S~$p$ states, which begins near $-0.55$~eV. Above, it touches the next band along lines in momentum space about $0.15$--$0.2$~eV above $E_F$, visible in Fig.~\ref{fig:lda} along $\Gamma$--M and K--$\Gamma$; these touchings form the nodal lines that give rise to the Weyl points in the ferromagnetic state once spin--orbit coupling is included~\cite{Liu2018}. On the momentum mesh used for the fit below, the band extends only from $-0.17$ to $0.30$~eV relative to $E_F$, and $E_F$ lies close to a peak of its density of states, a situation that favors a Stoner instability. Its Fermi surface (Fig.~\ref{fig:lda}, bottom) is a strongly corrugated, connected surface that opens and closes along $k_z$ and is far from cylindrical.

The orbital character of this band was identified in Ref.~\cite{Rossi2021} by projecting the LDA bands onto Co~$3d$ orbitals in local coordinate systems, rotated about the $c$ axis by $-\pi/12$, $\pi/12$, and $\pi/4$ for the three Co atoms of the kagome layer so as to follow the local $C_3$ symmetry of the Co triangles [Fig.~\ref{fig:orbitals}(a)]. In this basis [Fig.~\ref{fig:orbitals}(b)], a single band with large $d_{x^2-y^2}$ weight on all three Co sites crosses $E_F$, rising from just below $E_F$ at $\Gamma$ to about $0.3$~eV near the zone boundary, while the remaining $d_{x^2-y^2}$ weight is concentrated around $-2.5$~eV, where it is distributed over several bands that hybridize with other Co~$d$ and Sn and S~$p$ states. Near the zone boundary, about $0.2$~eV above $E_F$, the $d_{x^2-y^2}$ band crosses a band of $d_{z^2}$ character~\cite{Rossi2021}, so that the band at $E_F$ along M--K carries only small $d_{x^2-y^2}$ weight. The projection onto the local $d_{x^2-y^2}$ orbitals therefore defines a three-site kagome model, with a single band crossing $E_F$ and two bands around $-2.5$~eV, which Ref.~\cite{Rossi2021} parameterized with in-plane hoppings up to third neighbors. Since our interest is in the states at $E_F$, we refine this three-site parameterization by fitting it to the band at $E_F$ itself over the full three-dimensional Brillouin zone, following that band through the crossings; the three orbitals of the model are then effective orbitals of the band at $E_F$, of $d_{x^2-y^2}$ character near $\Gamma$,
\begin{equation}
H_{ij}(\mathbf{k})=E_d\,\delta_{ij}+\sum_{b}t_b\left[e^{i\mathbf{k}\cdot\mathbf{d}_b}\,\delta_{i,i_b}\delta_{j,j_b}+\mathrm{h.c.}\right],
\label{eq:tb}
\end{equation}
where the sum runs over bonds $b$ connecting site $i_b$ to site $j_b$ with displacement $\mathbf{d}_b$, and each amplitude $t_b$ enters as the matrix element itself. We keep the five shortest in-plane bonds and couplings between layers up to three apart, and fit the amplitudes to the LDA band at $E_F$ over the full three-dimensional Brillouin zone. Only the upper band of the model is fitted; the two lower bands represent the local $d_{x^2-y^2}$ weight near $-2.5$~eV, which in LDA is spread over several hybridized bands, and are not fitted individually. The model, the fitting procedure, and the full list of hopping amplitudes are given in Appendix~\ref{app:tb}.

\begin{figure}[t]
\centering
\includegraphics[width=\columnwidth]{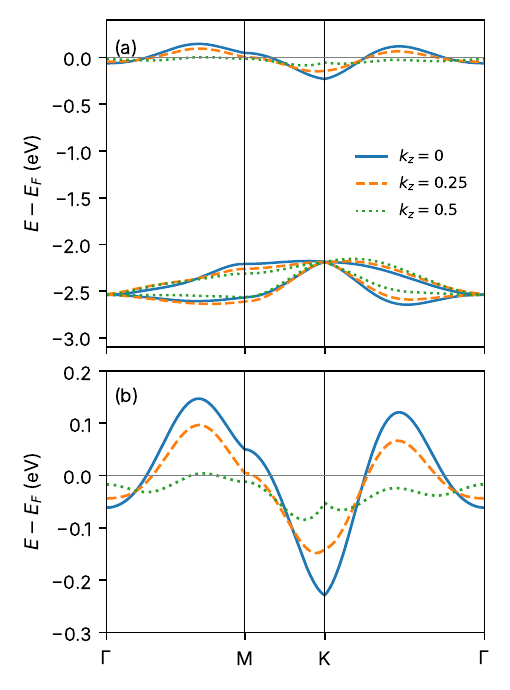}
\caption{Bands of the tight-binding model, Eq.~(\ref{eq:tb}), along $\Gamma$--M--K--$\Gamma$ in the planes $k_z=0$, $0.25$, and $0.5$ (in units of $2\pi/c$; the labels refer to the in-plane momentum). (a) All three bands. (b) The upper band near $E_F$.}
\label{fig:tb}
\end{figure}

\begin{figure*}[t]
\centering
\includegraphics[width=\textwidth]{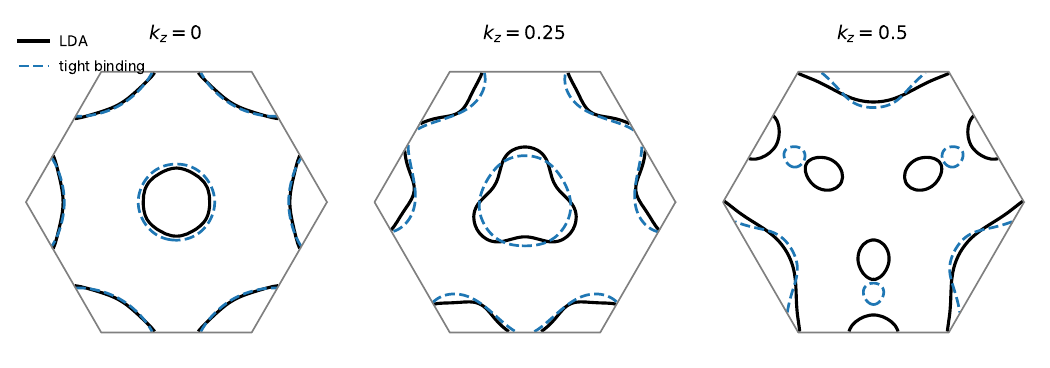}
\caption{Fermi surface of \CSS\ from LDA (solid) and from the tight-binding model of Eq.~(\ref{eq:tb}) (dashed), on the planes $k_z=0$, $0.25$, and $0.5$ in units of $2\pi/c$.}
\label{fig:fs}
\end{figure*}

The fit reproduces the LDA band with an rms deviation of $0.023$~eV within $0.1$~eV of $E_F$ (Appendix~\ref{app:tb}). The uppermost band extends from $-0.25$ to $0.14$~eV, a width of $0.39$~eV, and is separated by a gap of $1.84$~eV from the two lower bands, which meet at the K point as in the kagome lattice (Fig.~\ref{fig:tb}). The upper band changes appreciably from one $k_z$ plane to another, from a dispersive band at $k_z=0$ to a nearly flat band close to $E_F$ at $k_z=0.5$ [Fig.~\ref{fig:tb}(b)]. With the two lower bands filled and the upper band half filled, the model holds five electrons per unit cell; its level of half filling lies within 1.5~meV of that of the LDA band. Figure~\ref{fig:fs} compares the Fermi surfaces on the three symmetry-distinct planes $k_z=0$, $0.25$, and $0.5$ (in units of $2\pi/c$; the planes $k_z$ and $k_z+1$ differ only by an in-plane shift). The large sheets near the zone boundary are reproduced closely on all three planes. The pocket around $\Gamma$ is slightly too large at $k_z=0$ and lacks the trigonal warping of the LDA pocket at $k_z=0.25$. At $k_z=0.5$ the LDA band rises only about $0.07$~eV above $E_F$ to form three small hole pockets; in the model it stays slightly below $E_F$ there, and the pockets are missing.

Although \CSS\ is a layered material, the electronic structure of this band is strongly three dimensional. At fixed in-plane momentum the LDA band disperses along $k_z$ by $0.23$~eV on average and by up to $0.38$~eV, comparable to its in-plane width; at the K point, for example, it oscillates between $-0.15$ and $-0.03$~eV. Because the band is narrow and $E_F$ lies within it, no single $k_z$ plane is representative of the whole: a two-dimensional kagome model fitted to the $k_z=0$ plane reproduces that cut of the Fermi surface well, but it corresponds to a band filled to only about a quarter per spin instead of the stoichiometric half filling. The three-dimensional model is needed both to reproduce the Fermi surface and to keep the correct electron count, which controls the correlation physics discussed below.

\subsection{Overdamped boson model}
\label{sec:obm}

Near $T_C$ the electrons interact by exchanging spin fluctuations. We couple the electron spin to a fluctuating local magnetization, $H_{\mathrm{int}}=-g\sum_i\mathbf{m}_i\cdot\boldsymbol{\sigma}_i$, with a coupling constant $g$ of the order of the on-site Coulomb interaction. At second order in $g$, the exchange of a magnetization fluctuation enters the electron self-energy through the effective interaction
\begin{equation}
W(\mathbf{q},\omega)=-n_c\,g^2\chi(\mathbf{q},\omega)=-\frac{V(\mathbf{q})}{\omega_m(\mathbf{q})-i\omega},
\label{eq:W}
\end{equation}
with $\chi$ of Eq.~(\ref{eq:obm}), $V(\mathbf{q})=n_c g^2\chi_0\Gamma_0 q$, and $\omega_m(\mathbf{q})=\Gamma_0q(1+\xi^2q^2)$. Here $n_c$ is the number of fluctuating components of the magnetization: $n_c=1$ for fluctuations of the moment along the easy axis (Ising-like) and $n_c=3$ for isotropic (Heisenberg) fluctuations, which add the two transverse components. Because the self-energy contains $\langle\boldsymbol{\sigma}\cdot\boldsymbol{\sigma}\rangle$, spin fluctuations enter it with the same sign as an attractive interaction, and Eq.~(\ref{eq:W}) has exactly the form used for charge fluctuations near density-wave instabilities~\cite{Wan2026,Tian2026}, with the boson spectral function
\begin{equation}
B(\mathbf{q},\omega)\equiv-\frac{1}{\pi}\,\mathrm{Im}\,W(\mathbf{q},\omega)=\frac{V(\mathbf{q})}{\pi}\,\frac{\omega}{\omega^2+\omega_m(\mathbf{q})^2}.
\end{equation}

The model is characterized by four parameters. The first is the strength. The static interaction $W(\mathbf{q},0)=-n_cg^2\chi_0/(1+\xi^2q^2)$ is a Lorentzian of width $1/\xi$, and we measure its overall strength by $\bar U=\int\!d^dq/(2\pi)^d\,|W(\mathbf{q},0)|$, with a cutoff $\Lambda$ at the scale of the Brillouin zone; in two dimensions $\bar U=n_cg^2\chi_0L/(4\pi\xi^2)$ with $L=\ln(1+\Lambda^2\xi^2)$. Since $\chi_0\propto\xi^2$ near $T_C$, $\bar U$ stays finite (in two dimensions up to the logarithm) as the transition is approached: the interaction does not become stronger overall but taller and narrower, concentrating a fixed weight at $\mathbf{q}=0$. The second is the correlation length $\xi$, which grows as $T\to T_C$; for a layered material $\xi^2q^2$ is replaced by $\xi_\parallel^2q_\parallel^2+\xi_z^2q_z^2$. The third is the Landau damping $\Gamma_0$, set by the decay of a magnetization fluctuation into particle--hole pairs near the Fermi surface, $\mathrm{Im}\,\chi\propto\omega/(v_Fq)$ for $\omega\ll v_Fq$, and hence by the Fermi velocity $v_F$. The fourth is $n_c$. Together they fix the characteristic frequency $\omega_m(\mathbf{q})$, at which $B$ peaks. Its value at $q\sim1/\xi$, $\omega_\xi=\omega_m(1/\xi)=2\Gamma_0/\xi$, vanishes at $T_C$ as $\xi^{-3}$ (dynamical exponent $z=3$), and because the magnetization is conserved, $\omega_m(\mathbf{q})\to0$ as $q\to0$ at any distance from the transition. Spin--orbit coupling breaks this conservation and leaves a small $\omega_m(0)$.

When $T\gg\omega_\xi$, the fluctuations are slow compared with the temperature and act on the electrons as a frozen, spatially random exchange field. Its root-mean-square amplitude $\Delta_T$ follows from the static weight of Eq.~(\ref{eq:W}),
\begin{equation}
\Delta_T^2=T\bar U .
\label{eq:DT}
\end{equation}
For a ferromagnet near $T_C$ this classical regime follows from the conservation of the order parameter: the uniform magnetization is the total spin, which commutes with the Hamiltonian in the absence of spin--orbit coupling, so its long-wavelength fluctuations can relax only by transporting spin and become arbitrarily slow as $q\to0$.

\subsection{One-loop self-energy and the limit of infinite correlation length}
\label{sec:oneloop}

In the one-loop approximation, the self-energy is
\begin{equation}
\Sigma(\mathbf{k},i\omega_n)=-T\sum_{n'}\int\!\frac{d^dq}{(2\pi)^d}\,W(\mathbf{q},i\omega_n-i\omega_{n'})\,G_0(\mathbf{k}+\mathbf{q},i\omega_{n'}),
\label{eq:sigma}
\end{equation}
where $G_0$ is the Green's function of the band at $E_F$. For $q\to0$ the vertex of the uniform magnetization in this band is unity, and interband scattering is negligible because the band is separated from the others. Two regimes must be distinguished. In the quantum regime, $T\ll\omega_\xi$, the boson is fast and Eq.~(\ref{eq:sigma}) reduces to the Hertz--Millis theory of a nearly ferromagnetic metal~\cite{Hertz1976,Millis1993}: the quasiparticles acquire a mass enhancement that grows as $\xi$ in two dimensions and as $\ln\xi$ in three. Unlike for a boson at finite wave vector~\cite{Tian2026}, the Fermi-surface average of this enhancement is not bounded as the transition is approached, because every electron is scattered within its own neighborhood on the Fermi surface. Near $T_C$, however, the system is in the classical regime, $T\gg\omega_\xi$, where the zero-frequency term of Eq.~(\ref{eq:sigma}) dominates and
\begin{equation}
\Sigma(\mathbf{k},\omega)=T\!\int\!\frac{d^dq}{(2\pi)^d}\,\frac{|W(\mathbf{q},0)|}{\omega-\xi_{\mathbf{k}+\mathbf{q}}+i0^+}.
\label{eq:sigmastatic}
\end{equation}
The electrons scatter elastically off the frozen field, and the frequency dependence of $\Sigma$ describes splitting and broadening rather than a mass renormalization.

\textit{Infinite correlation length.} As $\xi\to\infty$ at fixed $\bar U$, $|W(\mathbf{q},0)|\to(2\pi)^d\bar U\,\delta(\mathbf{q})$: the field becomes uniform over the whole crystal, and each electron is scattered only into itself. Equation~(\ref{eq:sigmastatic}) then gives
\begin{equation}
\Sigma(\mathbf{k},\omega)=\frac{\Delta_T^2}{\omega-\xi_{\mathbf{k}}+i0^+},
\label{eq:sigmadelta}
\end{equation}
so that the Green's function has two poles of equal weight at $\omega=\xi_{\mathbf{k}}\pm\Delta_T$. At one loop, every band is split by $2\Delta_T$ and every sheet of the Fermi surface is replaced by two, as in a ferromagnet with exchange splitting $2\Delta_T$, but with the two spin species mixed because the field has no fixed orientation.

In the limit of infinite correlation length the problem can also be solved exactly, by averaging the Green's function over the distribution of the uniform field $\mathbf{h}=g\mathbf{m}$, with $\langle h^2\rangle=\Delta_T^2$:
$A(\mathbf{k},\omega)=\langle\tfrac12[\delta(\omega-\xi_{\mathbf{k}}-h)+\delta(\omega-\xi_{\mathbf{k}}+h)]\rangle_{\mathbf{h}}$. The result depends on the statistics of the field [Fig.~\ref{fig:oneloop}(a); see Appendix~\ref{app:exact} for the derivation]. For a field of fixed magnitude, as for well-formed local moments, the exact result coincides with the one-loop result. For Gaussian fluctuations of an Ising-like moment, $A(\mathbf{k},\omega)=e^{-x^2/2\Delta_T^2}/(\sqrt{2\pi}\Delta_T)$ with $x=\omega-\xi_{\mathbf{k}}$, a single broadened peak with no splitting at all. For Gaussian fluctuations of a Heisenberg moment, the magnitude $|\mathbf{h}|$ has a Maxwell distribution and $A(\mathbf{k},\omega)=3\sqrt{3}\,x^2e^{-3x^2/2\Delta_T^2}/(\sqrt{2\pi}\Delta_T^3)$, a pseudogap at $\xi_{\mathbf{k}}$ with maxima at $x=\pm\sqrt{2/3}\,\Delta_T$. Whether the exchange splitting survives above $T_C$, the question raised by the photoemission experiments~\cite{LiuDF2021,Belopolski2021,Rossi2021}, is therefore decided by the distribution of the magnitude of the fluctuating field, $|\mathbf{h}|$, which the one-loop approximation does not capture; this motivates the simulations of Sec.~\ref{sec:mc}.

\begin{figure*}[t]
\centering
\includegraphics[width=\textwidth]{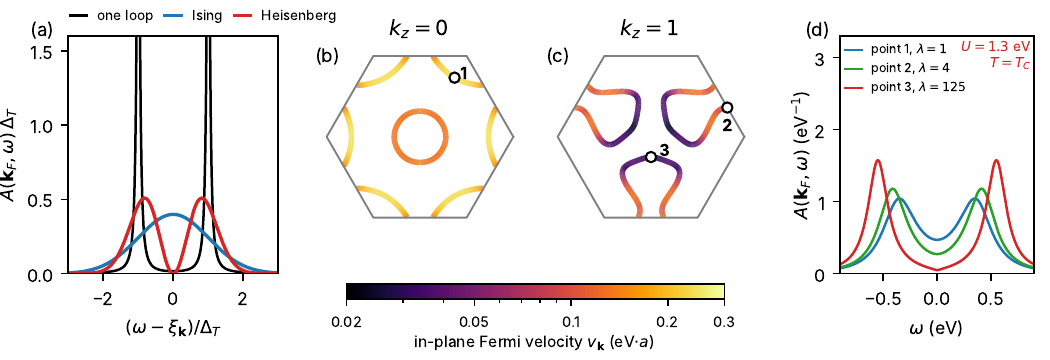}
\caption{Static spin fluctuations and the electrons near $T_C$. (a) Limit of infinite correlation length: spectral function at the Fermi surface in the one-loop approximation for the self-energy, Eq.~(\ref{eq:sigmadelta}) (equal to the exact result for a field of fixed magnitude; broadened for display), and exact results for Gaussian fluctuations of an Ising-like and of a Heisenberg moment. (b,c) Fermi surface of the tight-binding model in the planes $k_z=0$ and $k_z=1$ (in units of $2\pi/c$), colored by the in-plane Fermi velocity $v_{\mathbf{k}}$, which sets the one-loop scattering rate $|\mathrm{Im}\,\Sigma(\mathbf{k}_F,0)|=\pi\Delta_T^2\xi/(Lv_{\mathbf{k}})$ of Eq.~(\ref{eq:sigmaxi}); the circles labeled 1--3 mark the Fermi momenta at which the spectral functions of Fig.~\ref{fig:spectra} are computed. (d) One-loop spectral functions, Eq.~(\ref{eq:sigmaxi}), at points 1--3, with the parameters obtained from the MC simulations at $T_C$ for $U=1.3$~eV (Sec.~\ref{sec:tc}), $\Delta_T=0.33$~eV and $\xi=1.5a$, and $\Lambda=\pi/a$.}
\label{fig:oneloop}
\end{figure*}

\textit{Finite correlation length.} For finite $\xi$, the partners of an electron at $\mathbf{k}$ are the states $\mathbf{k}+\mathbf{q}$ with $q\lesssim1/\xi$, with energies $\xi_{\mathbf{k}+\mathbf{q}}\simeq\xi_{\mathbf{k}}+v_{\mathbf{k}}q_\parallel$, where $q_\parallel$ is the component of $\mathbf{q}$ along the velocity $\mathbf{v}_{\mathbf{k}}$. A spread of $\mathbf{q}$ perpendicular to $\mathbf{v}_{\mathbf{k}}$ only slides the partner along the Fermi surface and costs no energy, so every state has a continuum of partners at the Fermi level, as for the sliding nesting of the kagome lattice~\cite{Tian2026}. For the two-dimensional Ornstein--Zernike form of Eq.~(\ref{eq:W}), the integral in Eq.~(\ref{eq:sigmastatic}) can be done in closed form,
\begin{equation}
\Sigma(\mathbf{k},\omega)=\frac{\Delta_T^2}{L\,\Gamma_{\mathbf{k}}}\,\frac{2\,\mathrm{arcsinh}\,w-i\pi}{\sqrt{1+w^2}},\qquad
w=\frac{\omega-\xi_{\mathbf{k}}}{\Gamma_{\mathbf{k}}},\quad \Gamma_{\mathbf{k}}=\frac{v_{\mathbf{k}}}{\xi}.
\label{eq:sigmaxi}
\end{equation}
At the bare quasiparticle energy, the scattering rate $|\mathrm{Im}\,\Sigma|=\pi\Delta_T^2\xi/(Lv_{\mathbf{k}})$ grows linearly with the correlation length and inversely with the local Fermi velocity. Far from it, $\mathrm{Re}\,\Sigma\simeq\Delta_{\mathrm{eff}}^2/(\omega-\xi_{\mathbf{k}})$ with $\Delta_{\mathrm{eff}}^2=(2\Delta_T^2/L)\ln(2|\omega-\xi_{\mathbf{k}}|/\Gamma_{\mathbf{k}})$, a level repulsion from the partner continuum that recovers Eq.~(\ref{eq:sigmadelta}) as $\xi\to\infty$. The quasiparticle peak splits into two when
\begin{equation}
\lambda_{\mathbf{k}}\equiv\frac{\Delta_T^2\xi^2}{L\,v_{\mathbf{k}}^2}>\frac12 ,
\label{eq:lambda}
\end{equation}
a precursor of the exchange splitting that first appears where the Fermi velocity is small. The static spin fluctuations therefore act on the electrons with a momentum selectivity set entirely by the local Fermi velocity, not by nesting. In \CSS\ this selectivity varies strongly with $k_z$ [Figs.~\ref{fig:oneloop}(b) and \ref{fig:oneloop}(c)]: on the plane $k_z=0$ the in-plane Fermi velocity varies only between $0.13$ and $0.24$~eV$\cdot a$ and the scattering is nearly uniform, whereas on the plane $k_z=1$, where the Fermi surface passes close to saddle points of the band, it falls to $0.025$~eV$\cdot a$ and the scattering is strongly enhanced there. Figure~\ref{fig:oneloop}(d) shows the one-loop spectra at points 1--3 for the field strength and correlation length obtained from the simulations at $T_C$ (Sec.~\ref{sec:tc}). The field is strong enough that $\lambda_{\mathbf{k}}>1/2$ at all three points ($\lambda\approx1.3$, 4, and 125), so that one loop predicts split peaks everywhere, most sharply at the slow point 3, at energies of about $\pm0.35$ to $\pm0.55$~eV. The linearization fails where $v_{\mathbf{k}}\to0$, and the band curvature sets the scale, which enhances the effect further, and in three dimensions the linear growth with $\xi$ becomes logarithmic. Since the one-loop approximation overestimates the splitting for Gaussian fluctuations, as the limit of infinite correlation length shows, these results identify where the effects of the fluctuations concentrate on the Fermi surface, while their form, splitting or broadening, requires the exact treatment of Sec.~\ref{sec:mc}.

\section{Static Monte Carlo simulations}
\label{sec:mc}

\subsection{Method}
\label{sec:mcmethod}

To treat the frozen fluctuations beyond the one-loop approximation for the self-energy, Eq.~(\ref{eq:sigma}), we use the static auxiliary-field Monte Carlo method, known also as the static-path approximation or the Monte Carlo--mean-field method~\cite{Yunoki1998,Dagotto2001,Kumar2006,Mukherjee2014}. We refer to it below simply as MC, to distinguish it from determinant quantum Monte Carlo (DQMC), which we use in Sec.~\ref{sec:dqmc}. We add an on-site Hubbard interaction on the Co sites to the tight-binding model of Eq.~(\ref{eq:tb}),
\begin{equation}
H=H_0+U\sum_i n_{i\uparrow}n_{i\downarrow},
\label{eq:hubbard}
\end{equation}
where
\begin{equation}
H_0=\sum_{ij\sigma}t_{ij}\,c^\dagger_{i\sigma}c_{j\sigma}
\label{eq:h0}
\end{equation}
is the tight-binding Hamiltonian of Eq.~(\ref{eq:tb}) in real space: $i$ and $j$ run over the Co sites, $t_{ii}=E_d$, $t_{ij}$ for $i\neq j$ are the in-plane and interlayer hopping amplitudes of Tables~\ref{tab:tbin} and \ref{tab:tbz}, and $n_{i\sigma}=c^\dagger_{i\sigma}c_{i\sigma}$. We decouple the interaction in the spin channel with a Hubbard--Stratonovich field and keep only its static component, as justified in Sec.~\ref{sec:obm}. The partition function then becomes an integral over classical exchange fields $\boldsymbol{\phi}_i$ on the Co sites,
\begin{equation}
Z\simeq\int\prod_i d\boldsymbol{\phi}_i\;e^{-S[\boldsymbol{\phi}]/T},\qquad
S[\boldsymbol{\phi}]=\sum_i\frac{|\boldsymbol{\phi}_i|^2}{U}+F_{\mathrm{el}}[\boldsymbol{\phi}],
\label{eq:Z}
\end{equation}
where
\begin{equation}
F_{\mathrm{el}}[\boldsymbol{\phi}]=-T\sum_n\ln\!\left[1+e^{-(\varepsilon_n[\boldsymbol{\phi}]-\mu)/T}\right]
\label{eq:Fel}
\end{equation}
is the free energy of non-interacting electrons in the field configuration, and $\varepsilon_n[\boldsymbol{\phi}]$ are the eigenvalues of $H_0-\sum_i\boldsymbol{\phi}_i\cdot\boldsymbol{\sigma}_i$. The charge part of the decoupling is absorbed into the chemical potential $\mu$, which we adjust to keep five electrons per unit cell. We use isotropic (Heisenberg) fields, which include both the longitudinal and the transverse fluctuations of the magnetization. The model of Sec.~\ref{sec:model} has no spin--orbit coupling, so the simulations contain no magnetic anisotropy: the action is invariant under a global rotation of all fields, and no direction of the moments is preferred. In \CSS\ spin--orbit coupling makes the $c$ axis an easy axis, which suppresses the transverse fluctuations at long wavelengths; this effect is not included in the simulations.

Since $e^{-F_{\mathrm{el}}/T}=\det[1+e^{-(H[\boldsymbol{\phi}]-\mu)/T}]>0$ for every configuration, the method has no sign problem, and it contains two familiar limits. As $T\to0$, the integral is dominated by the minimum of $S$, which is unrestricted Hartree--Fock theory with $\boldsymbol{\phi}_i=U\langle\mathbf{m}_i\rangle/2$, where $\mathbf{m}_i$ is the spin polarization of site $i$. For weak fields, expanding $F_{\mathrm{el}}$ to second order gives $S\simeq\sum_{\mathbf{q}}|\boldsymbol{\phi}_{\mathbf{q}}|^2[1/U-\chi_0(\mathbf{q})]$, the random-phase approximation, whose instability $U\chi_0(\mathbf{q})=1$ is the Stoner criterion. Between these limits the method includes the thermal fluctuations of both the amplitude and the orientation of the exchange field to all orders, with the electrons treated exactly in each configuration. It therefore allows local moments to form above $T_C$ and $T_C$ to fall below its Stoner value, but it omits the quantum, time-dependent fluctuations of the field, which is justified when they are slow compared with the temperature, as near $T_C$.

We sample $e^{-S/T}$ by single-site Metropolis updates of the fields on clusters of $L\times L\times L_z$ rhombohedral unit cells ($3L^2L_z$ Co sites) with periodic boundary conditions. The change of $F_{\mathrm{el}}$ in an update is computed in the travelling-cluster approximation~\cite{Kumar2006}, by exact diagonalization of the Hamiltonian of a cluster centered on the updated site, which contains all sites of its own and the two adjacent layers within an in-plane distance $2a$ (127 Co sites); on all three Co sublattices this cluster contains 99.7\% of $\sum_j t_{ij}^2$ of the updated site and gives the change of $F_{\mathrm{el}}$ to within 3--6\% of its value for the full lattice. The convergence of the results with the size of this cluster is examined in Appendix~\ref{app:cluster}. Because the stacking of the layers along $c$ can be slow to equilibrate, we add global moves that reverse the field on an entire layer or on a block of adjacent layers, with the change of $F_{\mathrm{el}}$ computed by diagonalization of the full cluster, and we take $L_z$ to be a multiple of 4 so that modulated stackings are allowed. We use clusters with $L=8$ and $L=10$ and $L_z=4$ (768 and 1200 Co sites; for $L=10$ with global moves every 100 and measurements every 20 sweeps) at $U=0.72$, $1.3$, and $1.6$~eV, and, starting from random fields, 1000 thermalization and 1500 measurement sweeps, with global moves every 50 sweeps and measurements every 10 sweeps. We run five independent simulations with different random seeds for each cluster size and temperature (at $U=1.6$~eV and $L=10$, between one and five), and quote $T_C$ as their mean and standard deviation.

Measurements use the eigenstates of the full cluster. From the site polarizations $\mathbf{m}_i$ we obtain the magnetization $\mathbf{M}_l$ of each layer and its Binder cumulant, $U_4=5/3-\langle M_l^4\rangle/\langle M_l^2\rangle^2$, which measures the shape rather than the size of the distribution of $\mathbf{M}_l$: it is $2/3$ in the ordered phase, where the magnitude of $\mathbf{M}_l$ is fixed, and $0$ in the disordered phase, where $\mathbf{M}_l$ is a sum of many weakly correlated local moments and, by the central limit theorem, has an isotropic Gaussian distribution, even though each moment keeps a nearly fixed magnitude. Unlike the magnetization, which remains finite on a finite cluster above $T_C$, $U_4$ changes between these limits in a narrow interval around $T_C$, and we take $T_C$ at its midpoint, $U_4=1/3$ (Appendix~\ref{app:binder}). The width of this interval decreases as the cluster grows, and in a three-dimensional system the curves for different sizes cross at a universal value at $T_C$. In \CSS\ the magnetic order is quasi-two-dimensional: isotropic Heisenberg moments within a single layer cannot order at finite temperature, and they order only through the weaker coupling between layers, where the structure factor along $c$ identifies the stacking. On the clusters accessible here the curves for $L=8$ and 10 do not cross but shift slightly to lower temperature with increasing $L$ [Fig.~\ref{fig:curie}(b)]. We therefore define $T_C$ for each cluster size as the temperature at which $U_4$ is midway between its two limits, and estimate the uncertainty from the spread of independent runs; the values for $L=8$ and 10 agree within this uncertainty.

The fields themselves give the parameters of the overdamped boson model: the local mean-square field is $\Delta_T^2=\langle|\boldsymbol{\phi}_i|^2\rangle$ above $T_C$, and the second moment of the static structure factor $\langle|\boldsymbol{\phi}_{\mathbf{q}}|^2\rangle$ within a layer gives the in-plane correlation length. Finally, the spectral function is obtained by exact diagonalization of stored configurations, unfolded onto a continuous momentum grid with twisted boundary conditions~\cite{Tian2026} and averaged over configurations, and the self-energy follows as $\Sigma(\mathbf{k},\omega)=G_0^{-1}(\mathbf{k},\omega)-\langle G(\mathbf{k},\omega)\rangle^{-1}$.

\subsection{Curie transition and parameters of the overdamped boson model}
\label{sec:tc}

\begin{figure*}[t]
\centering
\includegraphics[width=\textwidth]{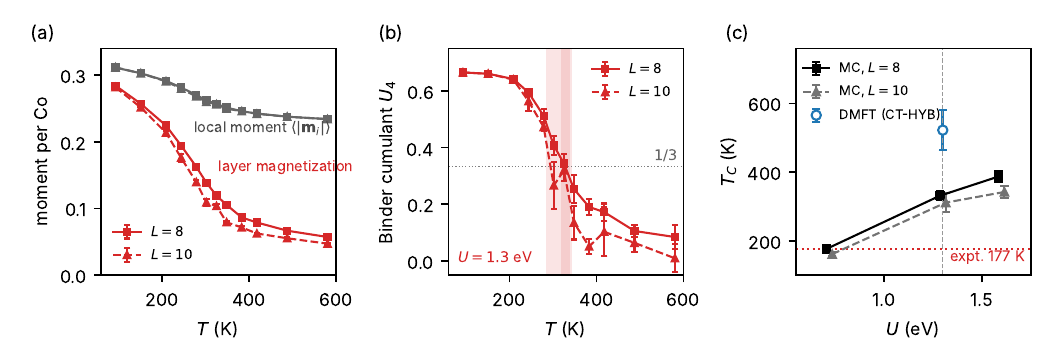}
\caption{Curie transition in the MC simulations with Heisenberg fields. (a) Root-mean-square magnetization of a layer (red) and mean local moment $\langle|\mathbf{m}_i|\rangle$ per Co (gray) versus temperature for $U=1.3$~eV, on clusters with $L=8$ (squares) and $L=10$ (triangles). (b) Binder cumulant of the layer magnetization, $U_4=5/3-\langle M_l^4\rangle/\langle M_l^2\rangle^2$, which is $2/3$ in the ordered phase and $0$ in the disordered phase, for the same simulations; the dotted line marks the midpoint used to define $T_C$, and the shaded bands the resulting $T_C$ with its uncertainty for $L=8$ and 10. Points and error bars in (a) and (b) are the mean and standard error of five runs. (c) $T_C$ versus $U$ for $L=8$ and 10 (mean and standard deviation of the runs), compared with the experimental value (dotted) and with single-site DMFT at $U=1.3$~eV (open circle; the bar spans the two temperatures that bracket the transition); the vertical dashed line marks $U=1.3$~eV, which reproduces the exchange splitting of LSDA and is used in this work.}
\label{fig:curie}
\end{figure*}

Figure~\ref{fig:curie} summarizes the simulations. On cooling, the magnetization of each kagome layer grows, while the local moment changes little [Fig.~\ref{fig:curie}(a)]. Taking $T_C$ at the midpoint of the Binder cumulant [Fig.~\ref{fig:curie}(b)], we find that $T_C$ rises with $U$ [Fig.~\ref{fig:curie}(c)]: a larger $U$ produces larger local moments and a stronger effective exchange between them. The experimental $T_C=177$~K is reproduced for $U\approx0.7$~eV: at $U=0.72$~eV we find $T_C=176\pm9$~K for $L=8$ and $161\pm5$~K for $L=10$. At this $U$, however, the exchange splitting of the band at $E_F$ in the ordered state, $Um\simeq0.20$~eV, is only about half of that found in LSDA, $0.37$--$0.39$~eV for the $d_{x^2-y^2}$ band (Sec.~\ref{sec:topo}). The LSDA splitting is reproduced for $U=1.3$~eV, for which $Um\simeq0.40$~eV and the magnetization of a layer at the lowest temperature simulated (93~K), $0.28$ per Co, is close to the measured moment of about $0.3\,\mu_B$ per Co~\cite{Vaqueiro2009,Schnelle2013}. Since we want to follow the Weyl points of the LSDA band structure into the paramagnetic state, we use $U=1.3$~eV in what follows. For this $U$ the simulations give $T_C=331\pm13$~K for $L=8$ and $311\pm28$~K for $L=10$; with a larger update cluster $T_C$ drops to about $305$~K (Appendix~\ref{app:cluster}), so that the calculated $T_C$ is $300$--$330$~K, about twice the experimental value; single-site DMFT at the same $U$ gives an even higher $T_C\approx510$~K (Sec.~\ref{sec:dmftlow}) and the same ordered splitting, $Um\simeq0.41$~eV. We therefore express temperatures in units of the calculated $T_C$.

Within each layer the order is ferromagnetic, but in the absence of further couplings the layers stack as a spiral with a turn of about $90^\circ$ per layer: neighboring layers are nearly uncorrelated, while second-neighbor layers are antiparallel. This stacking follows from the bare spin susceptibility of the three-dimensional band at $E_F$, which is largest at the corresponding wave vector along $c$. Ferromagnetic stacking requires an additional interlayer exchange of a few meV per Co, beyond the band at $E_F$ and beyond the three-band minimal model; this is small compared with $k_BT_C$ and affects the stacking but not the in-plane ordering studied here.

The transition is driven by the loss of correlations between local moments rather than by the loss of the moments themselves. The mean local moment decreases only from $0.31$ per Co at $0.3\,T_C$ to $0.26$ at $T_C$ and $0.23$ at $1.75\,T_C$ [Fig.~\ref{fig:curie}(a)], while the in-plane correlation length, which exceeds the size of the cluster in the ordered phase, is about $1.5a$ at $T_C$ and falls to about a lattice spacing at $1.5\,T_C$ ($L=8$); correspondingly, the correlation $\langle\hat{\mathbf{n}}_i\cdot\hat{\mathbf{n}}_j\rangle$ of the directions of nearest-neighbor moments decreases from $0.17$ at $T_C$ to $0.08$ at $1.5\,T_C$. The root-mean-square exchange field seen by the electrons, $\Delta_T=\langle|\boldsymbol{\phi}_i|^2\rangle^{1/2}$, is $0.33$~eV at $T_C$ and grows slowly above it, to $0.40$~eV at $1.75\,T_C$. These are the parameters of the overdamped boson model of Sec.~\ref{sec:obm} for \CSS: a field of a few tenths of an eV, comparable with the width of the band at $E_F$, with correlations extending over only one or two lattice spacings. In the language of Sec.~\ref{sec:oneloop}, the fluctuations act on the electrons through a broad continuum of partner states, $\Gamma_{\mathbf{k}}=v_{\mathbf{k}}/\xi$ of $0.02$ to $0.16$~eV at $T_C$, far from the limit of infinite correlation length.

\subsection{Spectral functions of electrons at the Fermi level}
\label{sec:spectra}

\begin{figure*}[t]
\centering
\includegraphics[width=\textwidth]{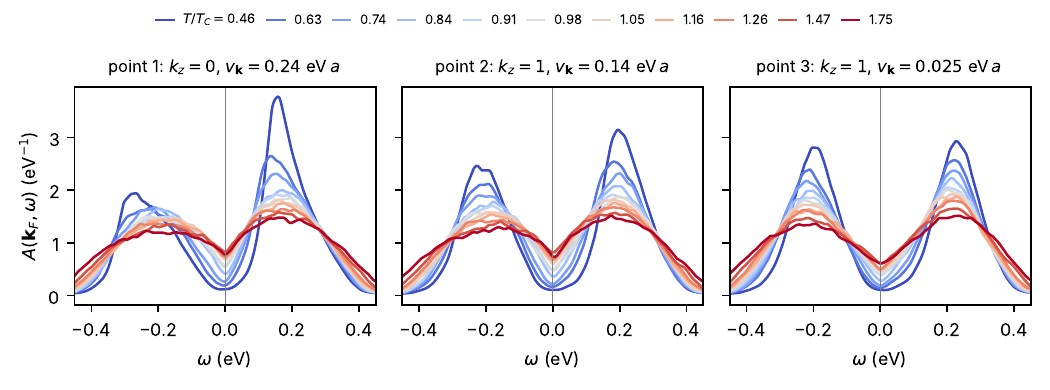}
\caption{Spectral functions at three Fermi momenta of the band at $E_F$ from the MC simulations ($U=1.3$~eV, $L=10$), at temperatures from $0.46\,T_C$ to $1.75\,T_C$ ($T_C=331$~K). The momenta, points 1--3 in Figs.~\ref{fig:oneloop}(b) and \ref{fig:oneloop}(c), lie on the planes $k_z=0$ and $k_z=1$ (in units of $2\pi/c$) and are labeled by the in-plane Fermi velocity $v_{\mathbf{k}}$; point 3 lies close to a saddle point of the band. Spin-summed spectra, averaged over 20 configurations, with a Lorentzian broadening of 10~meV.}
\label{fig:spectra}
\end{figure*}

We compute the spectral functions from stored field configurations of the simulations with $U=1.3$~eV on clusters with $L=10$, using twisted boundary conditions to place each chosen Fermi momentum $\mathbf{k}_F$ of the bare band on the momentum grid of the cluster, and resolving the spin along the magnetization of each layer. Figure~\ref{fig:spectra} shows the results at three Fermi momenta that differ in their in-plane Fermi velocity, marked 1--3 in Figs.~\ref{fig:oneloop}(b) and \ref{fig:oneloop}(c): a fast point on the plane $k_z=0$ (point 1, $v_{\mathbf{k}}=0.24$~eV$\cdot a$), and a fast (point 2, $0.14$~eV$\cdot a$) and a slow point (point 3, $0.025$~eV$\cdot a$, close to a saddle point of the band) on the plane $k_z=1$.

Below $T_C$ the spectra show the two exchange-split peaks of the ordered state, separated by about $0.42$~eV at $0.46\,T_C$. These peaks do not merge at $T_C$. Instead, the two-peak structure persists through the transition and up to at least $1.75\,T_C$, with peaks that broaden and a spectral weight at $E_F$ that fills in only gradually: relative to the maximum, it rises from $0.21$ at $T_C$ to $0.40$ at $1.75\,T_C$ at the slow point 3, and from $0.26$--$0.31$ to $0.49$--$0.53$ at the fast points 1 and 2. Above $T_C$ the electrons thus see a pseudogap at $E_F$ rather than a single broadened quasiparticle peak, and the pseudogap is deepest at the slow Fermi-surface point at every temperature, as anticipated in Sec.~\ref{sec:oneloop} from the dependence of the scattering on the local Fermi velocity. These spectra are converged with the size of the cluster: for $L=8$, at the same temperatures, the relative weight at $E_F$ differs from that for $L=10$ by at most $0.06$, and the positions of the peaks typically by $0.02$--$0.03$~eV, at most by $0.08$~eV at the fast points just below $T_C$, where the peaks are broadest.

The pseudogap has a simple origin. Above $T_C$ the local moments survive with nearly their full magnitude (Fig.~\ref{fig:curie}), while their orientations are correlated over only one or two lattice spacings. An electron therefore moves in an exchange field of roughly fixed magnitude and random direction, and its spectral weight is split, as in the limit of infinite correlation length for a Heisenberg moment discussed in Sec.~\ref{sec:oneloop}. The analogy is semi-quantitative: with the root-mean-square field $\Delta_T=0.33$~eV obtained from the simulations at $T_C$, that limit places the maxima at $\pm\sqrt{2/3}\,\Delta_T\simeq\pm0.27$~eV, somewhat beyond the peaks at $\pm0.20$ to $\pm0.24$~eV found at the slow point between $T_C$ and $1.75\,T_C$; the finite correlation length reduces the splitting through the level repulsion of Sec.~\ref{sec:oneloop}. The one-loop approximation of Sec.~\ref{sec:oneloop}, by contrast, overestimates the splitting near $T_C$ [Fig.~\ref{fig:oneloop}(d)], by a factor of about 1.7 at point 1, 1.9 at point 2, and 2.5 at the slow point 3. Resolving the spin along the magnetization of each layer makes the structure of the two peaks explicit. At point 3 the lower peak carries $89\%$ majority spin at $0.46\,T_C$, $67\%$ at $T_C$, and $58\%$ at $1.75\,T_C$, and the upper peak correspondingly minority spin; the remaining polarization above $T_C$ reflects the finite size of a layer of the cluster. At each site the two peaks thus belong to opposite spin directions relative to the local moment, while the average over the disordered moments mixes them equally. This is the disordered-local-moment regime~\cite{Pindor1983,Gyorffy1985}, which Ref.~\cite{Rossi2021} identified in \CSS\ above $T_C$. Persistent features of the magnetic state above $T_C$, a shoulder at high binding energy identified as a lower Hubbard band, have indeed been observed by photoemission~\cite{Rossi2021}. The static treatment omits the quantum dynamics of the moments, which is justified when they are slow on the electronic time scale. Determinant quantum Monte Carlo, on the other hand, includes the quantum fluctuations in full, and is the subject of the following section.

\section{Determinant quantum Monte Carlo and dynamical mean-field theory calculations}
\label{sec:dqmc}

The MC simulations neglect the dynamics of the fluctuations, which is justified near $T_C$ but not far above it, and they contain no local dynamical correlations. To assess both, we perform determinant quantum Monte Carlo (DQMC)~\cite{Blankenbecler1981,White1989}, which treats the Hubbard model of Eq.~(\ref{eq:hubbard}) exactly but is limited to high temperatures by the sign problem of the non-bipartite kagome lattice, and also utilize single-site dynamical mean-field theory (DMFT)~\cite{Georges1996,Kotliar2006}, which treats local correlations exactly but neglects non-local ones.

\subsection{Details of the simulations}
\label{sec:dqmcdetails}

Because DQMC in three dimensions is prohibitively expensive at temperatures where the sign is manageable, both calculations use the two-dimensional tight-binding model fitted to the $k_z=0$ plane. The upper band of this model has a width $W=0.366$~eV. We use mainly the stoichiometric filling of five electrons per unit cell ($n=5$), at which the uniform susceptibility of the free two-dimensional model is within 3--9\% of that of the three-dimensional one, and for comparison $n=4.45$, the filling of the LDA band in the $k_z=0$ plane, at which the density of states at $E_F$ is half as large. We take $U=1$, 1.5, and 2~eV, bracketing the value $U=1.3$~eV used in the MC simulations, on clusters of $5\times5$ unit cells (75 Co sites) with periodic boundary conditions, at inverse temperatures from $\beta=4$~eV$^{-1}$ down to the lowest temperature the sign allows, $\beta=28$~eV$^{-1}$ ($414$~K) at $U=1$~eV, 16~eV$^{-1}$ at $U=1.5$~eV, and 12~eV$^{-1}$ at $U=2$~eV, where the average sign has dropped to 0.14--0.39 with 128 independent runs. $T_C$ is out of reach at these values of $U$. The DQMC simulations use the code of Ref.~\cite{Ding2022} with a Trotter step $\Delta\tau=0.125$~eV$^{-1}$, $10^3$ warm-up and $2\times10^4$ measurement sweeps per run, and 16 to 128 independent runs per point, with jackknife errors over runs; reducing the Trotter step to $\Delta\tau=0.05$~eV$^{-1}$ (with the SmoQyDQMC package~\cite{SmoQy2024}, at $U=2$~eV and $\beta=4$ to 8~eV$^{-1}$) lowers all values of $Z$ defined below by $0.0002$ to $0.004$, nearly uniformly in momentum, far below the differences discussed in Sec.~\ref{sec:dqmchigh}. For $U=2$ to 8~eV and $\beta=4$ to 12~eV$^{-1}$ we checked them against the independent SmoQyDQMC package: 72 values of $\mathrm{Im}\,\Sigma(\mathbf{k},i\omega_0)$ agree within the statistical errors ($\chi^2=0.75$ per value). On $6\times6$ clusters the local self-energy changes by at most 1.3\% in $Z$ (defined below). The self-energy $\Sigma(\mathbf{k},i\omega_n)$, a $3\times3$ matrix in the orbital basis, is obtained from the Green's function by a Dyson equation after a moment-constrained spline transform from imaginary time to Matsubara frequency, with the Hartree--Fock part subtracted, symmetrization under the point group and time reversal, and jackknife error estimates; at $U=0$ the procedure reproduces the exact Green's function to $10^{-13}$. DMFT is solved for the same model and parameters with one impurity per Co site, using the continuous-time hybridization-expansion solver of the TRIQS library~\cite{TRIQS2015,CTHYB2016} with $10^6$ cycles and 16 iterations; at the converged hybridization the impurity problem is solved 8 more times with different random seeds, and we take as the error the larger of the spread of these solutions and the fluctuation over the last six iterations. Since DMFT has no sign problem, it extends below the DQMC temperatures, to $\beta=40$~eV$^{-1}$ ($290$~K).

As a measure of the self-energy we use the one-point quantity $Z=[1-\mathrm{Im}\,\Sigma(i\omega_0)/\omega_0]^{-1}$ at the lowest Matsubara frequency $\omega_0=\pi T$, evaluated for two different parts of the same DQMC self-energy $\Sigma_{ab}(\mathbf{k},i\omega_n)$, where $a,b$ label the three Co sites of the unit cell. The local self-energy
\begin{equation}
\Sigma_{\mathrm{loc}}(i\omega_n)=\frac{1}{N}\sum_{\mathbf{k}}\Sigma_{aa}(\mathbf{k},i\omega_n)=\Sigma_{aa}(\mathbf{R}=0,i\omega_n)
\end{equation}
is the on-site element, the same for the three sites by symmetry; it describes an electron that leaves and returns to the same Co site, and it is the quantity that single-site DMFT computes, so $Z_{\mathrm{loc}}$ is to be compared with the $Z$ of DMFT. The band self-energy
\begin{equation}
\Sigma_{\mathbf{k}}(i\omega_n)=\sum_{ab}u^*_{a}(\mathbf{k})\,\Sigma_{ab}(\mathbf{k},i\omega_n)\,u_{b}(\mathbf{k}),
\end{equation}
with $u(\mathbf{k})$ the Bloch eigenvector of the upper band, contains in addition the inter-site elements $\Sigma_{ab}(\mathbf{R}\neq0)$ with their Bloch phases, and is the self-energy of a quasiparticle in that band. We evaluate it at the momentum of the $5\times5$ cluster closest to the Fermi surface, which defines $Z_{\mathbf{k}_F}$. It is $Z_{\mathbf{k}_F}$, not $Z_{\mathrm{loc}}$, that is probed by photoemission at the Fermi surface. If the self-energy were purely local, the two would coincide; their difference, $Z_{\mathrm{loc}}-Z_{\mathbf{k}_F}$, measures the inter-site part of the self-energy as seen by the states at $E_F$.

A comment is in order on associating $Z$ with the quasiparticle residue $Z_{\rm qp}$ of the electrons at the Fermi level. At the temperatures of our DQMC simulations $\omega_0$ is $0.5$ to $3.6$ times the bandwidth, and the ratio $\mathrm{Im}\,\Sigma(i\omega_1)/\mathrm{Im}\,\Sigma(i\omega_0)$ is $0.5$ to $1.0$, compared with 3 for a self-energy linear in frequency. The reason is that at low frequency $-\mathrm{Im}\,\Sigma(i\omega_n)\simeq\gamma+(1/Z_{\rm qp}-1)\,\omega_n$ contains two different quantities: the intercept $\gamma=-\mathrm{Im}\,\Sigma(\omega=0)$ is the scattering rate, and the slope $1/Z_{\rm qp}-1=-\partial\mathrm{Re}\,\Sigma/\partial\omega|_{\omega=0}$ gives $Z_{\rm qp}$, the inverse of the mass enhancement. Inserting this form into the definition of $Z$ gives
\begin{equation}
\frac{1}{Z}=\frac{1}{Z_{\rm qp}}+\frac{\gamma}{\omega_0},
\label{eq:zzqp}
\end{equation}
so that $Z$ coincides with the quasiparticle residue only when the scattering rate is small compared with $\omega_0=\pi T$. A nearly constant $-\mathrm{Im}\,\Sigma(i\omega_n)$ would mean instead that $Z_{\rm qp}\approx1$ and that the scattering dominates: $Z$ would then measure the scattering rate in units of $\pi T$, $1/Z-1\simeq\gamma/\pi T$, and not a quasiparticle residue.

\subsection{Comparison at high temperatures}
\label{sec:dqmchigh}

\begin{figure*}[t]
\centering
\includegraphics[width=0.75\textwidth]{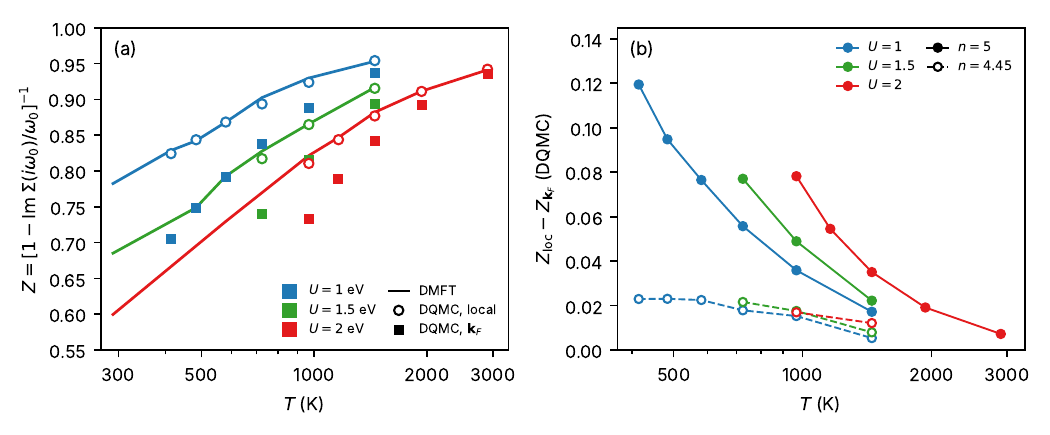}
\caption{DQMC and DMFT for the Hubbard model on the two-dimensional tight-binding model. (a) $Z=[1-\mathrm{Im}\,\Sigma(i\omega_0)/\omega_0]^{-1}$ versus temperature at five electrons per unit cell for $U=1$, 1.5, and 2~eV: DMFT (lines), the orbital-local self-energy of DQMC (open circles), and the band self-energy of DQMC at the Fermi momentum (squares). (b) Difference between the local and the Fermi-momentum $Z$ of DQMC, at $n=5$ (filled symbols) and $n=4.45$ (open symbols).}
\label{fig:dqmc}
\end{figure*}

The local self-energies of DQMC and DMFT agree closely [Fig.~\ref{fig:dqmc}(a)]. At $n=5$, over all 14 pairs of $U$ and $T$ calculated with both methods, $Z_{\mathrm{loc}}$ of DQMC and the $Z$ of DMFT differ on average by $-0.004$ and at most by $0.012$, comparable to the combined errors ($\chi^2=2.2$ per point). At $n=4.45$ the differences are slightly larger, on average $+0.010$ and at most $0.025$ over 11 points, which we attribute to the $5\times5$ cluster, whose free spectrum has no level within $59$~meV of this Fermi energy. At these temperatures single-site DMFT therefore describes the local correlations of the model essentially exactly. Throughout, the paramagnetic DMFT solution keeps a quasiparticle peak at $E_F$ and shows no pseudogap.

What DMFT misses is the inter-site part of the self-energy, and DQMC shows it growing on cooling [Fig.~\ref{fig:dqmc}(b)]. Projected onto the band at $E_F$, whose Bloch states are concentrated on the hexagons of the kagome lattice, the inter-site terms add coherently, so that $Z_{\mathbf{k}_F}$ lies below $Z_{\mathrm{loc}}$. At $n=5$ the difference grows steadily on cooling, from $0.017$ at $1450$~K to $0.119$ at $414$~K for $U=1$~eV and from $0.007$ at $2900$~K to $0.078$ at $967$~K for $U=2$~eV, together with the uniform spin susceptibility, whose enhancement over the free value reaches $\chi/\chi_0=2.9$ and $3.8$ at the lowest temperatures. At $n=4.45$, where the enhancement stays below $1.9$ and the system is far from a ferromagnetic instability, the difference saturates at about $0.02$. This is the signature of non-local correlations developing on approach to the ferromagnetic instability. Since photoemission at the Fermi surface measures $Z_{\mathbf{k}_F}$, while DMFT reproduces only $Z_{\mathrm{loc}}$, DMFT overestimates $Z_{\mathbf{k}_F}$ by this difference, already by $0.12$ at $414$~K for $U=1$~eV, and increasingly so on cooling. On $6\times6$ clusters the difference changes by up to $0.016$ but keeps its size and its growth on cooling. Within the DQMC window these correlations remain short ranged, with an in-plane correlation length of the spin fluctuations below $0.7a$, so the momentum selectivity of Sec.~\ref{sec:oneloop}, which requires a correlation length of several lattice spacings, has not yet developed. (The Fermi-momentum values come from the five inequivalent momenta of the $5\times5$ cluster and therefore cannot resolve longer-range structure.)

\subsection{Breakdown of the local approximation near $T_C$}
\label{sec:dmftlow}

\begin{figure*}[t]
\centering
\includegraphics[width=0.85\textwidth]{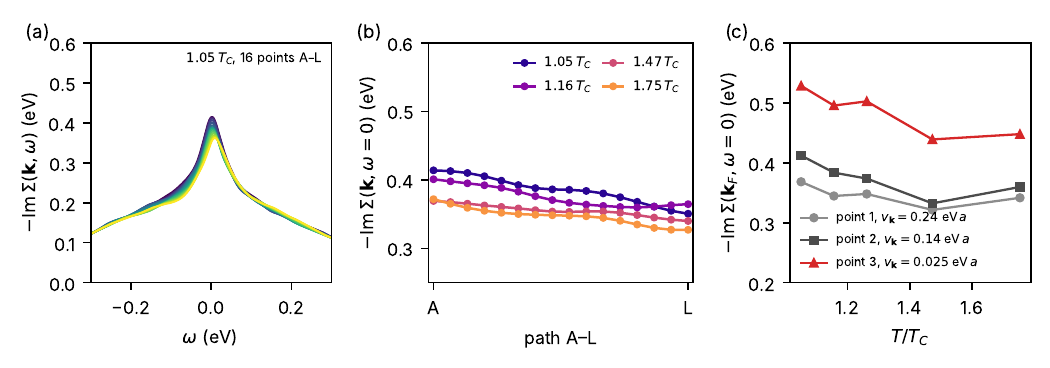}
\caption{Momentum and frequency dependence of the self-energy of the MC simulations ($U=1.3$~eV) above $T_C$. (a) $-\mathrm{Im}\,\Sigma(\mathbf{k},\omega)$ at 16 points of the path from A to L, which passes through the Weyl points (Sec.~\ref{sec:topo}), at $1.05\,T_C$ (colors from A to L; $L=8$). (b) Scattering rate at the Fermi level, $-\mathrm{Im}\,\Sigma(\mathbf{k},\omega=0)$, along the same path at four temperatures. (c) Scattering rate at the Fermi level, $-\mathrm{Im}\,\Sigma(\mathbf{k}_F,\omega=0)$, at the three Fermi-surface points of Fig.~\ref{fig:spectra}, with their bare Fermi velocities ($L=10$). Self-energies from $\Sigma=\omega-\xi_{\mathbf{k}}-G^{-1}$, with $G$ the Hilbert transform of the configuration-averaged spectral function, 20 configurations, broadening 10~meV.}
\label{fig:nonlocal}
\end{figure*}

The agreement between DQMC and DMFT at high temperatures shows that the self-energy is largely local there. This need not persist near $T_C$. In the overdamped boson model, scattering by fluctuations of correlation length $\xi$ depends on momentum through $\Gamma_{\mathbf{k}}=v_{\mathbf{k}}/\xi$, with $|\mathrm{Im}\,\Sigma(\mathbf{k}_F,0)|\propto\xi/v_{\mathbf{k}}$ [Eq.~(\ref{eq:sigmaxi})]: the self-energy is local only while $\xi$ is short compared with the lattice spacing, and its momentum dependence grows with $\xi$ as $T_C$ is approached. The DQMC results of Sec.~\ref{sec:dqmchigh} show the onset of this trend already far above $T_C$: while DMFT continues to reproduce the local self-energy, the difference between the Fermi-momentum and the local $Z$ grows sevenfold between $1450$ and $414$~K at $U=1$~eV, together with the ferromagnetic enhancement of the spin susceptibility.

The momentum-resolved self-energies of the MC simulations show that just above $T_C$, where $\xi\approx1.5a$ is still short, this momentum dependence remains weak. Figure~\ref{fig:nonlocal}(a) shows $-\mathrm{Im}\,\Sigma(\mathbf{k},\omega)$ at all 16 points of the path A--L at $1.05\,T_C$: the curves nearly coincide, with a peak at $E_F$ that is the self-energy of the pseudogap. At a fixed frequency, $\omega=0$, the rate varies along the path by only $2$--$5\%$ at all temperatures above $T_C$, from $0.35$ to $0.41$~eV at $1.05\,T_C$ [Fig.~\ref{fig:nonlocal}(b)]. The residual momentum dependence follows the local Fermi velocity, as the overdamped boson model predicts [Eq.~(\ref{eq:sigmaxi})]: at all temperatures above $T_C$ the slow point 3, with a Fermi velocity ten times smaller than that of point 1, has the largest scattering rate, about $0.5$~eV at $1.05\,T_C$, $30$--$40\%$ more than the fast points 1 and 2 [Fig.~\ref{fig:nonlocal}(c)]. The enhancement is much weaker than the $1/v_{\mathbf{k}}$ dependence of Eq.~(\ref{eq:sigmaxi}), because the linearization fails at the slow point and the rate cannot exceed the scale set by the field $\Delta_T$. Near $T_C$ the self-energy is therefore nearly local in momentum, and what distinguishes it from that of single-site DMFT is not its momentum dependence but its frequency dependence: a pseudogap rather than a quasiparticle peak, as we now show.

\begin{figure*}[t]
\centering
\includegraphics[width=\textwidth]{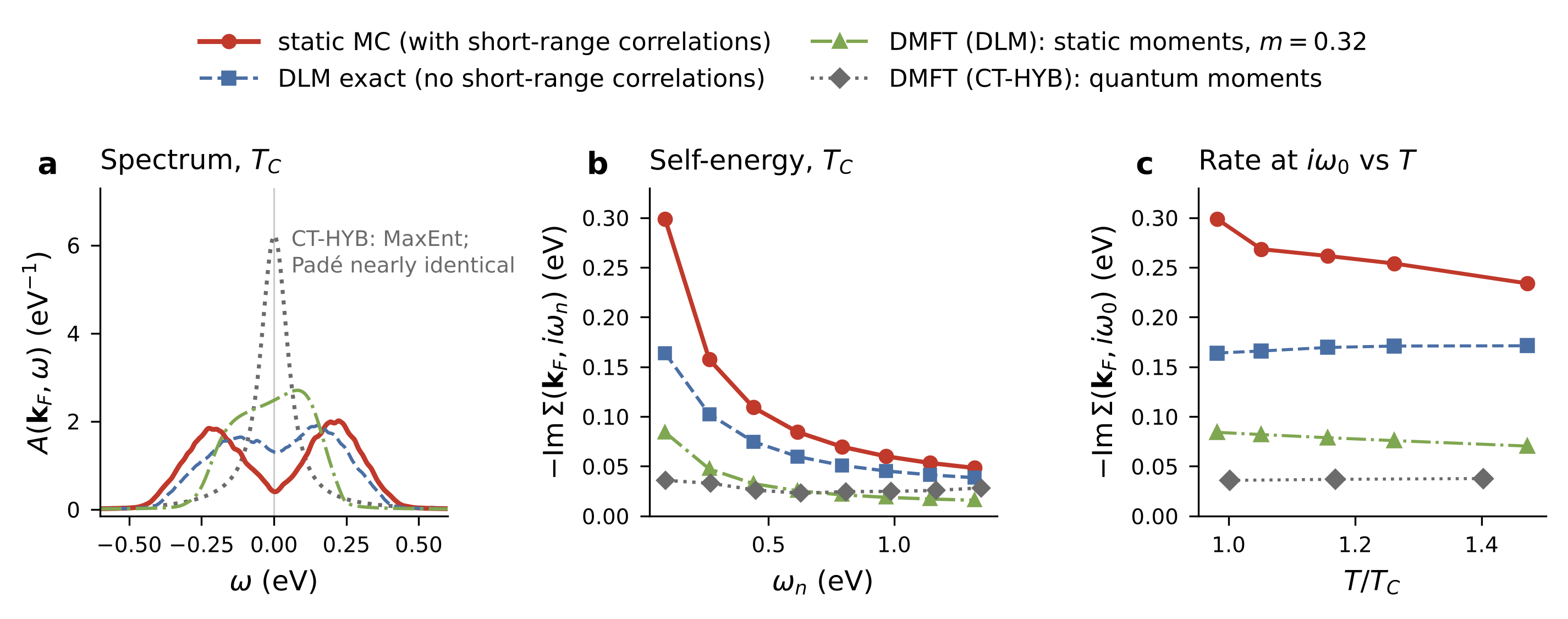}
\caption{Static MC, disordered local moments, and DMFT for the three-dimensional model at $U=1.3$~eV near $T_C$, at the slow Fermi point 3. Static MC: configurations of the simulations ($L=8$), with the short-range correlations of the moments. DLM exact: the same clusters with the magnitudes of the fields $|\boldsymbol{\phi}_i|$ of the MC configurations and random directions (no correlations between moments). DMFT (DLM): coherent-potential approximation for static moments of fixed size $m=0.32$. DMFT (CT-HYB): paramagnetic single-site DMFT with a continuous-time hybridization-expansion solver. (a) Spectral functions at $T_C$; the DMFT (CT-HYB) spectrum is continued to the real axis by the maximum-entropy method, and a Pad\'e continuation gives a nearly identical peak. For the static MC and DLM exact, $A(\mathbf{k}_F,\omega)=-\pi^{-1}\mathrm{Im}\,[\omega-\Sigma(\mathbf{k}_F,\omega)]^{-1}$ is shown at the slow Fermi point 3, while for the two DMFT calculations with local $\Sigma(\omega)$, $A(\mathbf{k}_F,\omega)=-\pi^{-1}\mathrm{Im}\,[\omega-\Sigma(\omega)]^{-1}$ is the same at every Fermi-surface point. (b) $-\mathrm{Im}\,\Sigma(\mathbf{k}_F,i\omega_n)$ from static MC and DLM exact at the slow point 3 compared with the local $-\mathrm{Im}\,\Sigma(i\omega_n)$ from DMFT (DLM) and DMFT (CT-HYB) at $T_C$. (c) $-\mathrm{Im}\,\Sigma(\mathbf{k}_F,i\omega_0)$ [static MC and DLM exact] and $-\mathrm{Im}\,\Sigma(i\omega_0)$ [DMFT (DLM) and DMFT (CT-HYB)] versus $T/T_C$, at the slow point 3 for static MC and DLM exact.}
\label{fig:methods}
\end{figure*}

To test the local approximation directly near $T_C$, we compare the MC simulations with single-site DMFT for the full three-dimensional model at the same $U=1.3$~eV, and, to separate the effects of static moments and of their correlations, with two descriptions of uncorrelated static moments (Fig.~\ref{fig:methods}): exact diagonalization of the MC clusters with the same field magnitudes but random, uncorrelated directions (DLM exact), and the coherent-potential approximation for disordered local moments of fixed size~\cite{Gyorffy1985} [DMFT (DLM)]. With five electrons per unit cell the upper band of the model is half filled, which might suggest a Mott transition at large $U$. Single-site DMFT, however, describes the correlations on a Co site, and in the site basis each Co orbital carries $5/3$ electrons, that is, $1/3$ of a hole, far from half filling. No Mott transition is therefore expected from single-site DMFT, and the correlation effects arise instead from the formation of local moments. We solve DMFT with a continuous-time hybridization-expansion (CT-HYB) quantum Monte Carlo solver, at $\beta=20$ to 65~eV$^{-1}$ (580 to 179~K).

Started from a polarized self-energy, the ferromagnetic DMFT solution has an ordered moment $m=n_\uparrow-n_\downarrow$ of $0.32$ per Co at 179~K, the same exchange splitting $Um\simeq0.41$~eV as the MC simulations, and a moment that decreases to $0.28$ at 332~K, $0.24$ at 387~K, and about $0.14$ at 464~K, and vanishes at 580~K. From the vanishing of the ordered moment, DMFT thus places $T_C$ between 464 and 580~K, about $510$~K, well above the $300$--$330$~K of the MC simulations, as expected from its mean-field treatment of the spatial fluctuations. In the paramagnetic solution, obtained by symmetrizing the spins at each iteration, the local self-energy remains that of a metal with a moderate scattering rate: $-\mathrm{Im}\,\Sigma(i\omega_0)$ is $0.036$~eV at 332~K, close to the $T_C$ of the MC simulations, and changes little with temperature, from $0.027$~eV at 179~K to $0.038$~eV at 580~K. Continued to the real axis, the paramagnetic DMFT spectrum at $T_C$ has a single quasiparticle peak at $E_F$ with a width of $0.09$~eV and no pseudogap [Fig.~\ref{fig:methods}(a)]. The slope of $\mathrm{Re}\,\Sigma(\omega)$ at $E_F$ is close to zero, so that the quasiparticle residue $Z_{\rm qp}=[1-\partial\mathrm{Re}\,\Sigma/\partial\omega]^{-1}_{\omega=0}\approx1$ and the band is not renormalized, and $-\mathrm{Im}\,\Sigma(\omega=0)$, the scattering rate, is a few hundredths of an eV, consistent with the width of the peak. The same follows on the imaginary axis from fits of $-\mathrm{Im}\,\Sigma(i\omega_n)=\gamma+(1/Z_{\rm qp}-1)\,\omega_n$ (Sec.~\ref{sec:dqmcdetails}), linear or with an added $\omega_n^2$ term, to the lowest two to eight Matsubara frequencies: at all temperatures from 179 to 580~K they give $Z_{\rm qp}=1.00\pm0.05$ and, at 332~K, $\gamma=0.035\pm0.005$~eV; $-\mathrm{Im}\,\Sigma(i\omega_n)$ is nearly independent of frequency, the signature of scattering by slowly fluctuating local moments rather than of a Fermi liquid. The single-frequency estimate, $Z=0.72$ at 332~K, is smaller only because of the scattering rate, as Eq.~(\ref{eq:zzqp}) shows: with $Z_{\rm qp}=1$, $\gamma=0.035$~eV, and $\omega_0=0.090$~eV, it gives $Z=0.72$. Paramagnetic DMFT at this $U$ thus describes a well-defined quasiparticle with a scattering rate of about $0.04$~eV, comparable to $k_BT$, and no mass enhancement: neither a narrowed band nor a pseudogap. A larger $U$ does not change this qualitatively: at $5/3$ electrons per Co site, single-site DMFT describes a doped Mott system, in which Hubbard bands separated by about $U$ form and take spectral weight from the quasiparticle peak, which narrows but persists at $E_F$, as we find up to $U=4$~eV. At this $U$ the local moment of DMFT fluctuates on the time scale of the electronic motion, whereas the splitting in the MC simulations comes from moments that are static on that scale near $T_C$.

The static MC self-energy at the same temperature is very different: at the slow Fermi point $-\mathrm{Im}\,\Sigma(\mathbf{k}_F,i\omega_0)=0.30$~eV, eight times the DMFT (CT-HYB) value, and the spectral weight at $E_F$ is only about $0.2$ of its maximum. Two intermediate calculations show where this difference comes from. In DMFT (DLM), where the impurity solver is given by the coherent-potential approximation for static moments~\cite{Pindor1983,Gyorffy1985}, we take a moment of fixed size $m=0.32$, the ordered moment of ferromagnetic DMFT, so that $|\boldsymbol{\phi}|=Um/2=0.21$~eV, and random directions. The rate rises to $0.084$~eV, about twice the CT-HYB value, but a single broad peak remains at $E_F$ ($A(0)/A_{\max}=0.92$). In DLM exact, we diagonalize the MC clusters with the field magnitudes of the MC configurations, shuffled among the sites and given random directions. The rate rises further, to $0.16$~eV, because the static fields of the MC simulations are larger, $\langle|\boldsymbol{\phi}_i|\rangle=0.30$~eV, than $Um/2$: at finite temperature the auxiliary field fluctuates in magnitude about its saddle-point value. The coherent-potential approximation with the same distribution of $|\boldsymbol{\phi}_i|$ gives nearly the same rate, $0.15$~eV, so that it is accurate for uncorrelated static moments. Still, only a shallow dip appears ($A(0)/A_{\max}=0.69$--$0.76$). The fact that uncorrelated static moments do not produce the pseudogap here follows from Sec.~\ref{sec:model}: a single-site theory has $\xi=0$ at any temperature, even at its own $T_C$, so the partner states $\mathbf{k}+\mathbf{q}$ of an electron span the whole band, the self-energy loses its pole at $\xi_{\mathbf{k}}$, and, for a field small compared with the width of the band at $E_F$ ($|\boldsymbol{\phi}|\approx0.2$--$0.3$~eV against $0.39$~eV), only a broadening remains; the splitting about $E_F$ requires partners with energies close to $\xi_{\mathbf{k}}$, which the short-range correlations of the MC simulations, $\langle\hat{\mathbf{n}}_i\cdot\hat{\mathbf{n}}_j\rangle=0.17$ and $\xi\approx1.5a$ at $T_C$, provide. The same single broadened band is found in the LDA+DLM calculation for \CSS\ of Ref.~\cite{Rossi2021}, in which the exchange-split bands of the ferromagnet collapse into one, without a pseudogap. The remaining increase of the rate, by a factor of $1.8$ over DLM exact at $T_C$, and the pseudogap itself therefore come from the short-range correlations of the moments, $\langle\hat{\mathbf{n}}_i\cdot\hat{\mathbf{n}}_j\rangle=0.17$ between nearest neighbors at $T_C$. These correlations weaken on heating, and the MC rate decreases toward the DLM-exact value [Fig.~\ref{fig:methods}(c)]. Near $T_C$ the local approximation thus fails in two ways that the momentum dependence alone does not reveal: the moments are static on the electronic time scale, which raises the scattering two- to fourfold, depending on their size, and they are correlated over a few lattice spacings, which turns the broadened peak into a pseudogap. The self-energy remains nearly local in momentum [Fig.~\ref{fig:nonlocal}], but its size and frequency dependence are set by inter-site correlations that no single-site theory contains. We use the self-energy of the MC simulations to follow the topological band crossings across $T_C$, as described in Sec.~\ref{sec:topo}.

\section{Evolution of topological band crossings across $T_C$}
\label{sec:topo}

\begin{figure*}[t]
\centering
\includegraphics[width=0.9\textwidth]{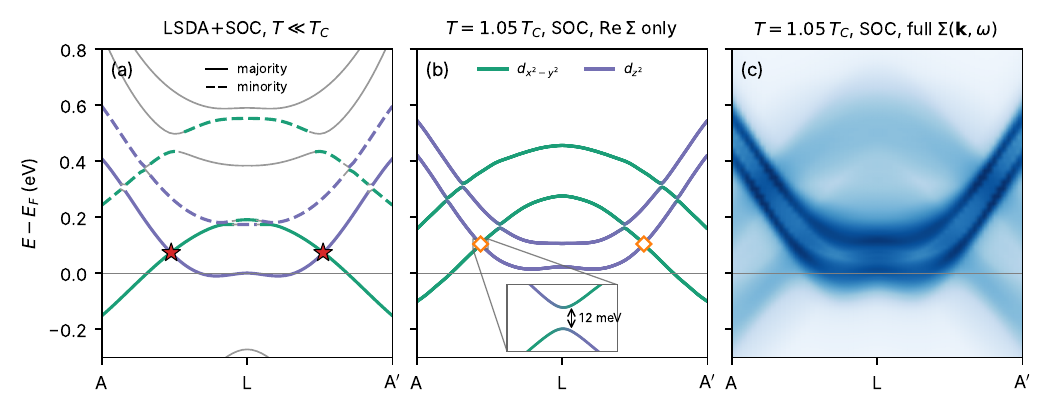}
\caption{Evolution of the topological band crossings across $T_C$ along the path A--L--A$'$ through the Weyl points. (a) LSDA bands with spin--orbit coupling in the ordered state, $T\ll T_C$; colors correspond to the $d_{x^2-y^2}$ band (green) and the $d_{z^2}$ band (purple), predominantly majority spin (solid) and minority spin (dashed); other bands gray. Symbols show the Weyl points. (b) Quasiparticle bands at $T=1.05\,T_C$ with the real part of the momentum- and frequency-dependent self-energy of the MC simulations ($U=1.3$~eV) embedded in the LDA bands. Each band splits into a lower and an upper Hubbard band that contain both spin directions. Open diamonds: crossings of the lower Hubbard bands, which form Dirac points gapped by about 12~meV by spin--orbit coupling; all other crossings are gapped by similar amounts. Inset: zoom on the Dirac point. (c) Spectral function at $T=1.05\,T_C$ with the full self-energy $\Sigma(\mathbf{k},\omega)$ and spin--orbit coupling.}
\label{fig:topo}
\end{figure*}

The Weyl points of \CSS\ arise where the band at $E_F$ crosses a band of different orbital character about $0.2$~eV above $E_F$. Without spin--orbit coupling the crossing in the majority-spin channel forms nodal rings in the mirror planes of the crystal, and spin--orbit coupling gaps these rings except at three pairs of Weyl points about $60$~meV above $E_F$~\cite{Liu2018,XuQ2018}. In the conventional picture of the transition the exchange splitting collapses at $T_C$, the majority and minority bands merge, and pairs of Weyl points of opposite chirality approach each other and annihilate, leaving the spin-degenerate crossings of the non-magnetic band structure~\cite{LiuDF2021,Belopolski2021}. The results of Secs.~\ref{sec:mc} and~\ref{sec:dqmc} suggest a different evolution. Since the local moments survive the transition with nearly their full magnitude, an electron above $T_C$ still sees a local exchange field, and each band splits into a lower and an upper band, the analogs of lower and upper Hubbard bands, separated by roughly the exchange splitting of the ordered state. Below $T_C$ these are the majority and minority bands; above $T_C$ each contains both spin directions in equal measure after the average over the orientations of the moments. Crossings of such spin-mixed bands are fourfold degenerate on average, so the Weyl points of the ferromagnet should turn into Dirac points of the averaged spectrum that remain close to the momenta and energies of the Weyl points, instead of moving to the crossings of the non-magnetic bands.

To test this we follow the two crossing bands along a straight path A--L--A$'$ through the L point, $(0,-1/\sqrt{3})\,2\pi/a$ in plane and $k_z=\tfrac12\,2\pi/c$, in the direction of the Weyl points of Ref.~\cite{XuQ2018}, from A $=(0,-0.345,-0.220)$ to A$'=(0,-0.809,1.220)$ (in units of $2\pi/a$, $2\pi/a$, and $2\pi/c$). The path lies in the mirror plane $k_x=0$ and passes through the two Weyl points of one nodal ring, at about one quarter and three quarters of its length. Along it we computed the LDA and LSDA bands together with the weights of the local $d_{x^2-y^2}$ orbitals of Sec.~\ref{sec:dft}. The band with $d_{x^2-y^2}$ character carries a weight of $0.51$--$0.61$, whereas the band it crosses, of $d_{z^2}$ character~\cite{Rossi2021}, has no $d_{x^2-y^2}$ weight at all on this path: the two bands have opposite mirror parity, which protects the crossing and also prevents any local self-energy that respects the mirror symmetry from mixing them. The LSDA bands with spin--orbit coupling are shown in Fig.~\ref{fig:topo}(a). Away from the crossings they follow, to within 15~meV, an almost rigid splitting of each non-magnetic band by its own exchange splitting $\Delta_n$, $0.37$--$0.39$~eV for the $d_{x^2-y^2}$ band and $0.17$--$0.20$~eV for the $d_{z^2}$ band, which acquires its moment through the intra-atomic exchange with the Co moment. The crossings of the two majority bands of $d_{x^2-y^2}$ and $d_{z^2}$ character are the two Weyl points on the path, at $+0.073$~eV and at $(0,-0.456,0.123)$ and $(0,-0.699,0.876)$ in units of $2\pi/a$, $2\pi/a$, and $2\pi/c$ [filled stars in Fig.~\ref{fig:topo}(a)], in agreement with Ref.~\cite{XuQ2018}.

We take the momentum- and frequency-dependent self-energy from the MC simulations of Sec.~\ref{sec:mc}. At each temperature we compute, with twisted boundary conditions as in Sec.~\ref{sec:spectra}, the spectral function of the band of the model at the momenta $\mathbf{k}$ of the path itself, at 16 points between A and L, on clusters with $L=8$ (the half between L and A$'$ follows by inversion through L). Measured from the bare band energy and expressed in units of the exchange splitting of the ordered state at the same $\mathbf{k}$, obtained from the spectrum at $0.46\,T_C$ ($0.22$~eV in the model), each spectrum gives a dimensionless line shape that contains the splitting, its temperature dependence, and the broadening by the fluctuations at that momentum. Symmetrized about the band energy, it defines through its Hilbert transform a self-energy $\tilde\Sigma_T(\mathbf{k},x)$ of the momentum and of a dimensionless frequency $x$. We embed it into the LDA band structure band by band,
\begin{equation}
G_n^{-1}(\mathbf{k},\omega)=\omega-\bar\varepsilon_n(\mathbf{k})-\tfrac12\Delta_n(\mathbf{k})\,\tilde\Sigma_T\!\left(\mathbf{k},\frac{\omega-\bar\varepsilon_n(\mathbf{k})}{\Delta_n(\mathbf{k})/2}\right),
\label{eq:embed}
\end{equation}
where $\bar\varepsilon_n$ and $\Delta_n$ are the center and the exchange splitting of band $n$ in LSDA. The LSDA bands thus fix how strongly each band couples to the moments, and the MC simulations fix the statistics of the moments and their effect on the electrons at each momentum. Without spin--orbit coupling the two bands do not mix on this path, and Eq.~(\ref{eq:embed}) treats each of them exactly within these assumptions. The real part of $\tilde\Sigma_T$, which produces the splitting, enters linearly in $\Delta_n$. The scattering rate, however, arises at second order in the coupling of the electron to the fluctuating moments, so for the $d_{z^2}$ band, whose coupling relative to that of the $d_{x^2-y^2}$ band we take as the ratio $r$ of their exchange splittings, we multiply $\mathrm{Im}\,\tilde\Sigma_T$ by a further factor $r\approx0.5$, which makes its broadening scale as $\Delta_n^2$. At low temperature Eq.~(\ref{eq:embed}) reduces to the LSDA bands.

We then include spin--orbit coupling. Above $T_C$ the configuration-averaged Green's functions of Eq.~(\ref{eq:embed}) are spin isotropic, so each of the two bands is a Kramers doublet on average, and spin--orbit coupling enters, to leading order, as a coupling $V$ between the two doublets,
\begin{equation}
G^{-1}(\mathbf{k},\omega)=\begin{pmatrix}G_{x^2-y^2}^{-1}(\mathbf{k},\omega)&-V\\-V^\dagger&G_{z^2}^{-1}(\mathbf{k},\omega)\end{pmatrix},
\label{eq:socembed}
\end{equation}
whose effect on the spectrum depends only on its strength $|v|=\bigl[\tfrac12\mathrm{Tr}\,V^\dagger V\bigr]^{1/2}$. We obtain $|v|=6$~meV from the gap of 12~meV that spin--orbit coupling opens at the crossing of the two bands in the non-magnetic LDA calculation. For the quasiparticle bands, the coupling between a Hubbard band of each orbital is $|v|z$, with $z$ the quasiparticle residue of the Hubbard bands. This leading-order treatment neglects the change of the scattering by the moments due to spin--orbit coupling, a correction of relative order $|v|/\Delta_n\sim 2\%$.

Figure~\ref{fig:topo} shows the result. Below $T_C$ [Fig.~\ref{fig:topo}(a)] the LSDA lower and upper bands of each orbital are the predominantly majority and minority bands, and the crossing of the majority bands is the Weyl point at $+0.073$~eV. Just above $T_C$, at $1.05\,T_C$, the real part of the self-energy alone [Fig.~\ref{fig:topo}(b)] keeps each band split into a lower and an upper Hubbard band, separated by somewhat less than the exchange splitting of the ordered state, and the crossing of the lower Hubbard bands persists at $+0.104$~eV, at almost the same energy and momentum as the original Weyl point. Now, however, each of the crossing bands contains both spin directions, and the crossing is a Dirac point of Kramers-degenerate bands of the averaged spectrum, which spin--orbit coupling gaps by about $12$~meV: above $T_C$ the Weyl point thus becomes a gapped Dirac point. The Dirac points above $T_C$ are therefore not formed by Weyl points of opposite chirality that move through the Brillouin zone and annihilate: each Weyl point stays close to where it was in the ferromagnet, and becomes a Dirac point because the disorder of the moments mixes both spin directions into each of the crossing bands.

With the full self-energy [Fig.~\ref{fig:topo}(c)] the four Hubbard bands remain visible as broadened bands at the same temperature. The broadening is strong for the $d_{x^2-y^2}$ band, about $0.1$~eV, whose weight between its lower and upper band fills in as in Fig.~\ref{fig:spectra}, and weaker for the $d_{z^2}$ band, which is coupled to the moments only through its smaller exchange splitting. The momentum dependence of the self-energy is weak at fixed frequency (Sec.~\ref{sec:dmftlow}): at $T_C$ the scattering rate at the Fermi level varies by only a few percent along the path, and the larger variation of the rate at the band energy reflects mainly the distance of the band from $E_F$. Replacing $\tilde\Sigma_T(\mathbf{k},x)$ by its average over the path, a self-energy local in momentum, shifts the crossings by at most $13$~meV and leaves the Dirac points and their gaps essentially unchanged; what matters for the crossings is the pseudogap form of the self-energy, set by the static, correlated moments, which no single-site theory produces (Fig.~\ref{fig:methods}).

The loss of the Weyl points by disorder of the local moments, rather than by annihilation of Weyl points of opposite chirality, has a distinct consequence for the surface Fermi arcs. ARPES finds that the arcs fade on warming and are absent at and above $T_C$~\cite{LiuDF2021,Rossi2021,Belopolski2021}, which Refs.~\cite{LiuDF2021,Belopolski2021} attribute to the annihilation of Weyl points of opposite chirality as the exchange splitting collapses. In our results the local splitting does not collapse, and the arcs disappear for a different reason. Each Dirac crossing above $T_C$ is formed by bands of disordered spin, so that its net chiral charge vanishes, and since spin--orbit coupling gaps it, it is no longer protected by symmetry. More fundamentally, the chirality of the exchange-split bands is defined only within regions of aligned moments, whose size is the correlation length, $\xi\approx1.5a$ at $T_C$ and less above it. The appearance of a surface Fermi arc requires it to be defined over at least the decay length of the arc into the bulk. The arcs should therefore lose coherence and spectral weight as the moments disorder, rather than shrink to zero length as the Weyl points approach each other.

\section{Conclusion}
\label{sec:concl}
We have studied the electrons of \CSS\ near its Curie temperature with a three-dimensional tight-binding model of the band at the Fermi level, fitted to the local-density approximation, and an on-site interaction $U$, treating the slow spin fluctuations near $T_C$ as static exchange fields sampled by Monte Carlo. The experimental Curie temperature, $T_C=177$~K, is reproduced for $U\approx0.7$~eV, but at this $U$ the exchange splitting of LSDA is underestimated by a factor of about two. Since our goal is to follow the topological band crossings across $T_C$, starting from the LSDA band structure, we use $U=1.3$~eV, which reproduces the LSDA exchange splitting and gives $T_C\approx300$--$330$~K.

The Curie transition in this description is a loss of orientational order, not of the moments. The local moment decreases only from $0.31$ to $0.26$ per Co between $0.3\,T_C$ and $T_C$, while the correlation length of the moments falls to about one and a half lattice spacings at $T_C$. The electrons at the Fermi level therefore do not see the exchange splitting close. Above $T_C$ their spectral weight remains split into two peaks with a pseudogap at $E_F$, which fills in only gradually up to at least $1.75\,T_C$.

We found that this pseudogap lies beyond single-site DMFT. At the same $U$, DMFT gives the same ordered moment but a $T_C$ of about $510$~K, and above it a well-defined quasiparticle peak with no mass enhancement ($Z_{\rm qp}=1.00\pm0.05$) and a scattering rate of about $0.04$~eV, six to eight times smaller than in the Monte Carlo simulations. Static but uncorrelated moments raise this rate several times but still leave a broadened peak; the pseudogap requires, in addition, the short-range correlations between the moments. The self-energy near $T_C$ is nearly local in momentum, but its size and frequency dependence are set by these inter-site correlations.

Embedding the momentum- and frequency-dependent self-energies $\Sigma(\mathbf{k},\omega)$ of our Monte Carlo simulations into the density-functional band structure, we find that the Weyl points of the ferromagnet become, above $T_C$, Dirac points of the spin-mixed Hubbard bands, gapped by only about 12~meV by spin--orbit coupling and located at nearly the same energy and momentum. This offers an alternative picture to the conventional view of the migration and annihilation of Weyl points of opposite chirality: the Weyl points stay where they are but lose their chirality because the disordered moments mix both spin directions. In this picture the surface Fermi arcs vanish above $T_C$ because the chirality is defined only over the short correlation length of the moments, so that they should lose spectral weight rather than shrink to zero length, a prediction that scanning tunneling spectroscopy could test.

\begin{acknowledgments}
The work was supported by US DOE Grant No.~\mbox{DE-SC0026106}.
\end{acknowledgments}

\section*{Data availability}
The data and the Monte Carlo codes are available from the authors upon reasonable request. The SmoQyDQMC package~\cite{SmoQy2024}, used to cross-check the determinant quantum Monte Carlo simulations, and the TRIQS library~\cite{TRIQS2015,CTHYB2016}, used for the dynamical mean-field theory calculations, are publicly available.

\appendix

\section{Tight-binding model and fit}
\label{app:tb}

The model, Eq.~(\ref{eq:tb}), is defined on the rhombohedral lattice of \CSS\ with primitive vectors, in units of the in-plane lattice constant $a$, $\mathbf{a}_1=(1,0,0)$, $\mathbf{a}_2=(1/2,\sqrt{3}/2,0)$, and $\mathbf{a}_3=(1/2,\sqrt{3}/6,c/3a)$, with $c/a=2.45412$. The three Co sites of a layer are at $\mathbf{r}_1=(1/4,\sqrt{3}/4,0)$, $\mathbf{r}_2=(1/4,-\sqrt{3}/4,0)$, and $\mathbf{r}_3=(1/2,0,0)$, with the origin at the center of a kagome hexagon (the in-plane Sn site). The phases in Eq.~(\ref{eq:tb}) contain the true displacements between the sites, so that $H(\mathbf{k})$ is in the atomic gauge. Energies are in eV relative to the LDA Fermi level.

Within a layer we keep the five shortest symmetry-distinct bonds (Table~\ref{tab:tbin}). Two of them have the same length $a$ but are inequivalent: $t_3$ connects two sites along a straight chain of the kagome lattice, passing through an intermediate site, while $t_3'$ connects opposite sites across a hexagon. Between layers we include all Co--Co pairs in layers $\ell=1$, 2, and 3 above a given layer within an in-plane radius of $1.32a$, and group them into classes related by the $D_{3d}$ symmetry about the hexagon center, with one amplitude per class (Table~\ref{tab:tbz}). Classes with equal bond lengths are inequivalent by symmetry. With all interlayer amplitudes set to zero, the model reduces to a two-dimensional kagome model.

Only the uppermost band of the model is fitted, to the non-magnetic LDA band that crosses $E_F$, on a $36\times36$ in-plane mesh at 12 values of $k_z$ spanning the full period, $k_z=0,0.25,\ldots,2.75$ in units of $2\pi/c$. Points near $E_F$ carry ten times the weight of the others. Below $E_F$ the local $d_{x^2-y^2}$ weight is concentrated near $-2.5$~eV but distributed over several bands that hybridize with other Co~$d$ and Sn and S~$p$ states [Fig.~\ref{fig:orbitals}(b)], so the two lower bands of the model are not fitted individually. Instead they are held near their positions in the two-dimensional model at every $k_z$, and the interlayer amplitudes carry a ridge penalty. Without these constraints the Fermi surface is reproduced more closely, but only with interlayer amplitudes up to $0.13$~eV and lower bands spread between $-5.0$ and $-1.5$~eV, which we regard as unphysical.

The fit reproduces the LDA band with an rms deviation of 0.037~eV over all energies (maximum 0.23~eV), 0.023~eV within $0.1$~eV of $E_F$ (maximum 0.11~eV), and 0.021~eV within $0.03$~eV of $E_F$. On an independent LDA grid of $31\times31\times31$ points covering a full period, $0\le k_z\le1.5$, the rms deviation within $0.1$~eV of $E_F$ is $0.025$~eV, varying between $0.014$ and $0.030$~eV from plane to plane; the largest deviations occur along the line through $\Gamma$, where the LDA band is nearly independent of $k_z$ while the model disperses by about $0.13$~eV. On the planes $k_z=0.125$ and $0.375$, which were not used in the fit, the rms deviation within $0.1$~eV of $E_F$ is 0.021 and 0.026~eV. The upper band extends from -0.248 to 0.140~eV and the lower bands from -2.88 to -2.09~eV, with a gap of 1.84~eV between them. The upper band of the model is half filled at $1.5$~meV above the level at which the LDA band is half filled. The in-plane amplitudes are close to those of a purely two-dimensional fit to the $k_z=0$ plane, and the interlayer amplitudes are all of magnitude $\le 0.021$~eV.

\begin{table}[htb]
\caption{In-plane parameters of the tight-binding model (eV). $d$ is the bond length in units of $a$.}
\label{tab:tbin}
\begin{ruledtabular}
\begin{tabular}{llccr}
 & bond & $d/a$ & bonds/cell & value \\
\hline
$E_d$ & on site & -- & -- & $-1.6071$ \\
$t_1$ & nearest neighbor & $1/2$ & 6 & $+0.2312$ \\
$t_2$ & second neighbor & $\sqrt{3}/2$ & 6 & $+0.3741$ \\
$t_3$ & along a chain & $1$ & 6 & $-0.2241$ \\
$t_3'$ & across a hexagon & $1$ & 3 & $+0.3603$ \\
$t_4$ & fourth neighbor & $\sqrt{7}/2$ & 12 & $-0.0816$ \\
\end{tabular}
\end{ruledtabular}
\end{table}

\begin{table}[htb]
\caption{Interlayer amplitudes of the tight-binding model (eV). $\ell$ is the number of layers between the two sites, $d$ the bond length and $d_\parallel$ its in-plane projection, both in units of $a$.}
\label{tab:tbz}
\begin{ruledtabular}
\begin{tabular}{lccccr}
 & $\ell$ & $d/a$ & $d_\parallel/a$ & bonds/cell & value \\
\hline
$t^{z}_{1}$ & 1 & 0.8675 & 0.2887 & 6 & $+0.0027$ \\
$t^{z}_{2}$ & 1 & 1.0013 & 0.5774 & 3 & $-0.0207$ \\
$t^{z}_{3}$ & 1 & 1.0013 & 0.5774 & 6 & $+0.0144$ \\
$t^{z}_{4}$ & 1 & 1.1192 & 0.7638 & 12 & $-0.0133$ \\
$t^{z}_{5}$ & 1 & 1.3238 & 1.0408 & 12 & $+0.0065$ \\
$t^{z}_{6}$ & 1 & 1.4151 & 1.1547 & 6 & $+0.0154$ \\
$t^{z}_{7}$ & 1 & 1.4151 & 1.1547 & 3 & $+0.0089$ \\
$t^{z}_{8}$ & 1 & 1.5008 & 1.2583 & 12 & $-0.0129$ \\
$t^{z}_{9}$ & 2 & 1.6614 & 0.2887 & 6 & $+0.0113$ \\
$t^{z}_{10}$ & 2 & 1.7350 & 0.5774 & 6 & $+0.0053$ \\
$t^{z}_{11}$ & 2 & 1.7350 & 0.5774 & 3 & $-0.0050$ \\
$t^{z}_{12}$ & 2 & 1.8056 & 0.7638 & 12 & $+0.0081$ \\
$t^{z}_{13}$ & 2 & 1.9391 & 1.0408 & 12 & $-0.0079$ \\
$t^{z}_{14}$ & 2 & 2.0025 & 1.1547 & 3 & $-0.0148$ \\
$t^{z}_{15}$ & 2 & 2.0025 & 1.1547 & 6 & $-0.0034$ \\
$t^{z}_{16}$ & 2 & 2.0640 & 1.2583 & 12 & $-0.0012$ \\
$t^{z}_{17}$ & 3 & 2.4541 & 0.0000 & 3 & $-0.0107$ \\
$t^{z}_{18}$ & 3 & 2.5045 & 0.5000 & 12 & $+0.0105$ \\
$t^{z}_{19}$ & 3 & 2.6024 & 0.8660 & 6 & $-0.0059$ \\
$t^{z}_{20}$ & 3 & 2.6024 & 0.8660 & 6 & $-0.0054$ \\
$t^{z}_{21}$ & 3 & 2.6500 & 1.0000 & 6 & $+0.0018$ \\
$t^{z}_{22}$ & 3 & 2.6500 & 1.0000 & 6 & $+0.0019$ \\
$t^{z}_{23}$ & 3 & 2.6500 & 1.0000 & 6 & $-0.0001$ \\
$t^{z}_{24}$ & 3 & 2.7880 & 1.3229 & 12 & $-0.0049$ \\
$t^{z}_{25}$ & 3 & 2.7880 & 1.3229 & 12 & $-0.0009$ \\
\end{tabular}
\end{ruledtabular}
\end{table}

\section{Spectral function in the limit of infinite correlation length}
\label{app:exact}

For $\xi\to\infty$ the static field $\mathbf{h}=g\mathbf{m}$ is uniform, so that momentum is conserved and an electron at $\mathbf{k}$ is described in each configuration by the $2\times2$ Hamiltonian $\xi_{\mathbf{k}}-\mathbf{h}\cdot\boldsymbol{\sigma}$. Its eigenvalues are $\xi_{\mathbf{k}}\mp h$, with $h=|\mathbf{h}|$, for spin parallel and antiparallel to the field, and the spin-averaged spectral function is
\begin{equation}
A_{\mathbf{h}}(\mathbf{k},\omega)=\tfrac12\left[\delta(x-h)+\delta(x+h)\right],\qquad x=\omega-\xi_{\mathbf{k}},
\end{equation}
independent of the direction of the field. Since the field is static, the exact spectral function is the average of this expression over the distribution $P(h)$ of the magnitude of the field, normalized as $\int_0^\infty P(h)\,dh=1$ with $\langle h^2\rangle=\Delta_T^2$:
\begin{equation}
A(\mathbf{k},\omega)=\int_0^\infty dh\,P(h)\,\tfrac12\left[\delta(x-h)+\delta(x+h)\right]=\tfrac12P(|x|).
\label{eq:Aexact}
\end{equation}
For a field of fixed magnitude, $P(h)=\delta(h-\Delta_T)$, the spectral function has two sharp peaks at $x=\pm\Delta_T$. For a Gaussian Ising field, $h_z$ is Gaussian with variance $\Delta_T^2$, its magnitude has the half-Gaussian distribution $P(h)=2e^{-h^2/2\Delta_T^2}/(\sqrt{2\pi}\Delta_T)$, and
\begin{equation}
A(\mathbf{k},\omega)=\frac{e^{-x^2/2\Delta_T^2}}{\sqrt{2\pi}\,\Delta_T},
\end{equation}
a single peak at $x=0$. For a Gaussian Heisenberg field, each of the three components has variance $s^2=\Delta_T^2/3$, the magnitude has the Maxwell distribution $P(h)=\sqrt{2/\pi}\,h^2e^{-h^2/2s^2}/s^3$, and
\begin{equation}
A(\mathbf{k},\omega)=\frac{x^2e^{-x^2/2s^2}}{\sqrt{2\pi}\,s^3}=\frac{3\sqrt3\,x^2e^{-3x^2/2\Delta_T^2}}{\sqrt{2\pi}\,\Delta_T^3},
\end{equation}
which vanishes at $x=0$ and has maxima at $x=\pm\sqrt2\,s=\pm\sqrt{2/3}\,\Delta_T$: the phase-space factor $h^2$ of a three-component field makes small fields rare and opens a pseudogap.

The one-loop result, Eq.~(\ref{eq:sigmadelta}), gives
\begin{equation}
G(\mathbf{k},\omega)=\frac{1}{x-\Delta_T^2/x}=\frac12\left[\frac{1}{x-\Delta_T}+\frac{1}{x+\Delta_T}\right],
\end{equation}
which coincides with the exact result for a field of fixed magnitude. In general, expanding the average of the Green's function in powers of $1/x$ gives $G=\sum_{n\ge0}\langle h^{2n}\rangle/x^{2n+1}$, and the one-loop approximation amounts to replacing $\langle h^{2n}\rangle$ by $\Delta_T^{2n}$, which is exact only for a fixed magnitude. Gaussian fields have larger higher moments, $\langle h^{2n}\rangle=(2n-1)!!\,\Delta_T^{2n}$ for an Ising field and $(2n+1)!!\,\Delta_T^{2n}/3^n$ for a Heisenberg field, and resumming them produces the single peak or the pseudogap instead of two sharp peaks.

\section{Binder cumulant of a vector order parameter}
\label{app:binder}

For a scalar (Ising) order parameter $M$, Binder introduced the cumulant $U_4=1-\langle M^4\rangle/3\langle M^2\rangle^2$, which on a finite system is $2/3$ in the ordered phase and $0$ in the disordered phase and whose curves for different system sizes cross at $T_C$~\cite{Binder1981}. For an $n$-component order parameter $\mathbf{M}$, here the magnetization of a layer with $n=3$, we use its generalization
\begin{equation}
U_4=\frac{n+2}{n}-\frac{\langle M^4\rangle}{\langle M^2\rangle^2}
=\frac{2}{n}-\frac{\langle M^4\rangle-\langle M^2\rangle^2}{\langle M^2\rangle^2},
\label{eq:binder}
\end{equation}
with $M=|\mathbf{M}|$; for $n=3$, $(n+2)/n$ is $5/3$. The second form shows that $U_4$ measures the relative variance of $M^2$, that is, the shape of the distribution of $\mathbf{M}$ and not its size, so that it is independent of the normalization of $\mathbf{M}$.

In the ordered phase the magnitude $M$ fluctuates only weakly about its mean value $M_0$, $M^2\simeq M_0^2$, so that $\langle M^4\rangle=\langle M^2\rangle^2=M_0^4$, the variance in Eq.~(\ref{eq:binder}) vanishes, and $U_4=2/n=2/3$. The direction of $\mathbf{M}$, on the other hand, is not fixed on a finite cluster: the model is invariant under a global rotation of all fields, and since the simulations include no spin--orbit coupling (no magnetic anisotropy), no direction is preferred---in a long simulation $\mathbf{M}$ slowly explores all directions, making $\langle\mathbf{M}\rangle=0$ even below $T_C$. Rotating $\mathbf{M}$ requires a coherent rotation of all $N$ moments, whose rate decreases with $N$, so that in the thermodynamic limit the direction chosen on ordering is kept. This is why the order is measured by $M=|\mathbf{M}|$, and $U_4$ is built from its moments rather than from $\langle\mathbf{M}\rangle$.

In the disordered phase $\mathbf{M}=N^{-1}\sum_i\mathbf{m}_i$ is a sum of many local moments whose correlations extend only over the correlation length $\xi$. Once the layer contains many independent regions of size $\xi$, the central limit theorem gives an isotropic Gaussian distribution, $P(\mathbf{M})\propto\exp(-n M^2/2\langle M^2\rangle)$, whatever the distribution of each local moment, in particular even though each moment keeps a nearly fixed magnitude. Its Cartesian components $M_\alpha$, $\alpha=x,y,z$, are then independent, each with the distribution $p(M_\alpha)=e^{-M_\alpha^2/2\sigma^2}/(\sqrt{2\pi}\,\sigma)$, where $\sigma^2=\langle M^2\rangle/n$. The Gaussian integrals $\int_{-\infty}^{\infty}x^{2k}e^{-x^2/2\sigma^2}dx=(2k-1)!!\,\sqrt{2\pi}\,\sigma^{2k+1}$ give
\begin{equation}
\langle M_\alpha^2\rangle=\sigma^2,\qquad \langle M_\alpha^4\rangle=3\sigma^4,
\end{equation}
and, since different components are independent, $\langle M_\alpha^2M_\beta^2\rangle=\langle M_\alpha^2\rangle\langle M_\beta^2\rangle=\sigma^4$ for $\alpha\neq\beta$. With $M^2=\sum_\alpha M_\alpha^2$,
\begin{eqnarray}
\langle M^2\rangle&=&\sum_\alpha\langle M_\alpha^2\rangle=n\sigma^2,\nonumber\\
\langle M^4\rangle&=&\sum_{\alpha}\langle M_\alpha^4\rangle+\sum_{\alpha\neq\beta}\langle M_\alpha^2M_\beta^2\rangle\nonumber\\
&=&3n\sigma^4+n(n-1)\sigma^4=n(n+2)\sigma^4,
\end{eqnarray}
where the first sum has $n$ terms and the second $n(n-1)$. For $n=3$, $\langle M^2\rangle=3\sigma^2$ and $\langle M^4\rangle=9\sigma^4+6\sigma^4=15\sigma^4$. The same result follows from the distribution of the magnitude, the Maxwell distribution $P(M)=\sqrt{2/\pi}\,M^2e^{-M^2/2\sigma^2}/\sigma^3$, for which $\langle M^2\rangle=3\sigma^2$ and $\langle M^4\rangle=15\sigma^4$. Hence $\langle M^4\rangle/\langle M^2\rangle^2=(n+2)/n=15/9=5/3$, and $U_4=0$. The constant $(n+2)/n$ in Eq.~(\ref{eq:binder}) is chosen for this purpose; for an Ising order parameter, $n=1$, Eq.~(\ref{eq:binder}) is $3-\langle M^4\rangle/\langle M^2\rangle^2$, exactly three times Binder's cumulant, and runs from $2$ to $0$. For $n=3$ the ordered value is $2/n=2/3$, the same as that of Binder's cumulant.

\section{Convergence with the size of the update cluster}
\label{app:cluster}

To test the travelling-cluster approximation, we repeated the simulations at $U=1.3$~eV and $L=8$ at three temperatures around $T_C$, $T=0.024$, $0.028$, and $0.033$~eV, with update clusters of in-plane radius $R=1.5a$, $2a$ (used in the main text), and $2.5a$, all spanning the layer of the updated site and the two adjacent layers, and with a cluster of radius $2a$ spanning all four layers of the $L_z=4$ lattice. Each case uses the same three random seeds. Table~\ref{tab:cluster} lists the Binder cumulant, the magnetization of a layer, the mean local moment, and the root-mean-square field at $T=0.028$~eV, together with $T_C$ obtained, as in Sec.~\ref{sec:mc}, from the temperature at which $U_4=1/3$; the uncertainty of $T_C$ is estimated by resampling the runs.

\begin{table}[b]
\caption{Dependence of the MC results on the update cluster ($U=1.3$~eV, $L=8$, three runs each). The cluster is anisotropic: it contains all Co sites within an in-plane distance $R$ of the updated site in $N_z$ adjacent kagome layers centered on the layer of the updated site ($N_z=4$ spans all layers of the $L_z=4$ lattice). $N_c$: number of Co sites in the cluster. $U_4$, layer magnetization $m_l$, mean local moment $\langle|\mathbf{m}_i|\rangle$, and root-mean-square field $\phi_{\rm rms}$ at $T=0.028$~eV; $T_C$ from $U_4=1/3$. The cluster of the main text is $R=2a$, $N_z=3$.}
\label{tab:cluster}
\begin{ruledtabular}
\begin{tabular}{cccccccc}
$R$ & $N_z$ & $N_c$ & $U_4$ & $m_l$ & $\langle|\mathbf{m}_i|\rangle$ & $\phi_{\rm rms}$ (eV) & $T_C$ (K)\\
\hline
$1.5a$ & 3 & 71 & $0.40(5)$ & $0.143(6)$ & $0.267$ & $0.337$ & $342(10)$\\
$2a$ & 3 & 127 & $0.39(3)$ & $0.120(7)$ & $0.257$ & $0.326$ & $340(3)$\\
$2.5a$ & 3 & 201 & $0.31(6)$ & $0.102(2)$ & $0.252$ & $0.324$ & $317(10)$\\
$2a$ & 4 & 167 & $0.21(2)$ & $0.110(3)$ & $0.252$ & $0.323$ & $305(3)$\\
\end{tabular}
\end{ruledtabular}
\end{table}

The local quantities that determine the electronic spectra are converged: between the cluster of the main text and the larger clusters, the mean local moment and the root-mean-square field change by less than $2\%$, and the same holds at the other two temperatures. The Curie temperature is more sensitive, since it depends on how the moments of different layers and distant sites are correlated near the transition: it decreases by about $7\%$ when the in-plane radius is increased to $2.5a$, and by about $10\%$ when the cluster spans all layers, while $R=1.5a$ and $2a$ agree. The converged $T_C$ at $U=1.3$~eV is therefore about $300$~K, some 10\% below the value obtained with the cluster of the main text, and close to the value for $L=10$. Since all temperatures in the main text are given in units of the calculated $T_C$ and the spectra depend on the local fields, which are converged, this shift does not affect our conclusions.

\end{document}